\documentclass{article}
\usepackage{arxiv}
\usepackage[authoryear,round]{natbib}
\usepackage{authblk}

\usepackage[T1]{fontenc}
\usepackage[utf8]{inputenc}
\usepackage{amsmath,amssymb,mathtools,bm}
\usepackage{booktabs,tabularx,array,multirow}
\usepackage{graphicx}
\usepackage{float}
\usepackage{siunitx}
\usepackage{xcolor}
\usepackage[hidelinks]{hyperref}
\usepackage{microtype}
\usepackage[font=small,labelfont=bf]{caption}
\usepackage{placeins}
\usepackage{needspace}
\hypersetup{pdfauthor={Nathan A. Leo, Ricardo A. Lebensohn, Christopher M. Kube}}
\graphicspath{{./}}
\definecolor{authornote}{HTML}{A32020}

\newcommand{\dd}{\mathrm{d}}
\newcommand{\trans}{\mathsf{T}}
\newcommand{\qv}{\bm{q}_{v}}
\newcommand{\qs}{\bm{q}_{\sigma}}
\newcommand{\vvec}{\bm{v}}
\newcommand{\sigk}{\bm{\sigma}_{K}}

\newcommand{\Ck}{\bm{C}_{K}}
\newcommand{\dsigk}{\dot{\bm{\sigma}}_{K}}

\newcommand{\Sk}{\bm{S}_{K}}
\newcommand{\Aop}{\bm{A}_{h}}
\newcommand{\Kmat}{\bm{K}_{h}}
\newcommand{\norm}[1]{\left\lVert #1\right\rVert}

\newcommand{\seclink}[1]{\hyperref[#1]{Section~\ref*{#1}}}
\title{Energy-preserving material couplings for elastic waves in polycrystalline media}
\author[1]{Nathan A. Leo}
\author[2]{Ricardo A. Lebensohn}
\author[1]{Christopher M. Kube\thanks{Corresponding author: \texttt{kube@psu.edu}}}
\affil[1]{Department of Engineering Science and Mechanics, The Pennsylvania State University, University Park, PA 16802, USA}
\affil[2]{Theoretical Division, Los Alamos National Laboratory, Los Alamos, NM 87545, USA}
\date{December 2026}
\renewcommand{\shorttitle}{Energy-preserving couplings for polycrystalline media}
\begin{document}

\maketitle

\begin{abstract}
Ultrasonic waves lose amplitude in a polycrystal because stiffness changes from grain to grain. Simulating this loss, called attenuation, requires a method that does not create energy at grain boundaries. Staggered grids store stress components at different points, so updating one stress can require strain rates from a neighboring grain. The conventional rule for linking these points, or coupling, uses only the local stiffness. Neighboring grains then act on each other through different values, and the energy can grow without limit. We construct two couplings that keep the standard grid and conserve energy with all 21 elastic constants. The triangular coupling splits the stiffness into a triangular matrix and its transpose. The octant coupling sums the elastic energy over eight parts of each cell. We prove that both store positive elastic energy for any grain arrangement and stiffness contrast. In a polycrystal with 21 independent constants, the conventional coupling increased the energy by ten orders of magnitude, while both new couplings conserved a discrete energy to machine precision. The triangular coupling also gives the Schr\"odinger form used by quantum algorithms. It is more accurate for wave speed, and the octant coupling for attenuation on coarse grids. We compare both with finite elements and scattering theory for aluminum, iron and lithium on 191 million cells. At equal grid spacing, the triangular solver ran on one GPU instead of two, with less than a quarter of the finite element memory and an estimated fourfold speedup.
\end{abstract}


\section{Introduction}
\label{sec:introduction}

A polycrystal is made of many small crystals, called grains. Each grain is stiffer in some directions than in others, and its orientation differs from that of its neighbors. Every grain boundary therefore scatters part of a passing wave \citep{Stanke1984,Weaver1990}. The wave that remains after averaging over many grain arrangements is called the coherent wave. Scattering reduces its amplitude, which we call attenuation, and shifts its phase, even when the total mechanical energy is conserved. A simulation that creates energy at grain boundaries cannot be trusted to measure this loss.

Such errors can arise on a staggered grid, which stores different components of stress and velocity at different points of each cell \citep{Virieux1986,Graves1996}. In a general crystal, each stress component depends on all six strain rates, through as many as 21 independent elastic constants. Some of those strain rates must be interpolated from nearby points, which may lie in another grain. We call the rule that combines them with the stiffness a coupling. The conventional coupling multiplies each interpolated strain rate by the stiffness at the point being updated \citep{Igel1995}. Two points on opposite sides of a grain boundary then act on each other through different stiffnesses. The energy they exchange need not balance, and the total can grow without limit. We call this coupling unpaired. Such instabilities have been reported for layered composites \citep{Quintanilla2018}.

\citet{Petersson2015} observed that it was not known how to place the 21 constants on a staggered grid so that the method is stable. The common response has been to change the grid. Rotated and fully staggered grids store all stress components together, which avoids the interpolation \citep{Saenger2000,Saenger2004,Lisitsa2010,Lisitsa2011,Sethi2023} but changes the error in wave speed \citep{Bernth2011}. Other methods store the unknowns at the grid nodes and conserve energy for general anisotropy \citep{Petersson2015,ALMQUIST2021109842}. \citet{Kristek2017} kept the staggered grid and averaged the material near interfaces. Stable couplings on staggered grids exist for Maxwell's equations \citep{Werner2007,Werner2013} and static elasticity \citep{Schneider2016,Ospald2019}. \citet{OReilly2020} faced the same interpolation problem for acoustic waves on curved grids. Their coupling that was stable on every grid was less accurate than one that was stable only on sufficiently regular grids. We are not aware of an energy-conserving coupling for elastic waves with all 21 constants on the standard staggered grid.

Such a coupling also matters for simulating these waves on a quantum computer. When the velocities and stresses are scaled so that their sum of squares is twice the mechanical energy \citep{Friedrichs1954}, the lossless wave equations take the form of the Schr\"odinger equation. Quantum algorithms for elastic waves use this form \citep{Bsch2025,Jin2025,SchadeWave,Xu2026,Nakanishi2026}, and circuits for three-dimensional waves have been built for homogeneous isotropic media \citep{Nakanishi2026}. In a polycrystal, the discrete equations keep this form only if the coupling conserves energy across every grain boundary.

We construct two energy-conserving couplings. In both, neighboring points act on each other through the same coefficient, so their exchange creates no energy. The first, the triangular coupling, writes the stiffness matrix as the product of a triangular matrix and its transpose, much like taking a square root. We interpolate the strain rates within one factor and use the transpose to return the result to the stress points. The elastic energy is then a sum of squares, which is positive for any grain arrangement and any stiffness contrast. The same factor gives the Schr\"odinger form directly, with nine unknowns per cell. Similar matched operators are established in diffusion and wave solvers \citep{Hyman1997,Lipnikov2014,Duru2014,OREILLY2017572}. The difficulty addressed here is the anisotropic stiffness. The second, the octant coupling, is adapted from the static elasticity methods above. It divides each cell into eight equal parts, or octants, and sums their elastic energies.

We prove that both couplings store positive elastic energy, derive the time-step limit, and test accuracy on grids with up to 100 cells per longitudinal wavelength. We then simulate waves in aluminum, iron and lithium on grids of 191 million cells. Lithium is a particularly sensitive test because its grains are strongly anisotropic \citep{Huang2022}, and a material with 21 independent elastic constants tests the most general case. On the same grain maps, we compare both couplings with finite elements \citep{VanPamel2017,Huang2020,Sha2020,Huang2021}, a finite difference method that solves for stress alone \citep{Kube2021,Bahreman2026} and scattering theory based on displacement \citep{Stanke1984,Weaver1990} and on energy \citep{Kube2026energy}.

\seclink{sec:continuum} and \seclink{sec:staggered-mechanics} derive the couplings, and \seclink{sec:verification} tests their stability and accuracy. \seclink{sec:configuration} describes the simulations, \seclink{sec:physical-results} compares attenuation and wave speed with the other methods, and \seclink{sec:cost} reports the computational cost.

\section{Energy structure of linear elastodynamics}
\label{sec:continuum}
Consider a lossless, perfectly bonded polycrystal with density $\rho>0$ and time-independent, positive-definite stiffness $\Ck$. In Kelvin notation, symmetric tensors have component order $xx,yy,zz,yz,xz,xy$ with the shear entries multiplied by $\sqrt{2}$, so ordinary vector products give tensor contractions \citep{HELNWEIN20012753,Nagel2016}. Let $\vvec$ denote particle velocity, $\sigk$ the Kelvin stress vector, $G$ the symmetric gradient in this notation and $D$ the divergence of the corresponding physical stress. In the absence of body forces,
\begin{equation}
 \rho\dot{\vvec}=D\sigk,\qquad
 \dsigk=\Ck G\vvec.
\end{equation}
Integration by parts in each grain cancels the internal surface terms by continuity of velocity and traction. For outward normal $\bm n$ the remaining power is
\begin{equation}
 E=\tfrac12\int_\Omega(\rho|\vvec|^2+\sigk^\trans\Ck^{-1}\sigk)\,\dd V,\qquad
 \dot E=\int_{\partial\Omega}\vvec\cdot(\bm\sigma\bm n)\,\dd A .
 \label{eq:continuum-power}
\end{equation}
At a free surface the traction vanishes. At a symmetry plane the normal velocity and tangential tractions vanish. Both conditions eliminate the boundary power. A prescribed pulse on the remaining surface supplies all external work.

Choose any invertible grain factor matrix $\bm R_K$ with $\Ck=\bm R_K^\trans\bm R_K$, representing the square-root of the elastic stiffness.  Define
\begin{equation}
 \qv=\sqrt{\rho}\,\vvec,\qquad
 \qs=\bm R_K^{-\trans}\sigk,\qquad
 e=\tfrac12(|\qv|^2+|\qs|^2).
\end{equation}
Here $e$ is the local energy density. The symmetric square root and a triangular factor give the same energy. Their distinction becomes important when the stress components occupy different grids.

For homogeneous boundary data, put $B=\bm R_K G\rho^{-1/2}$. The power identity gives the formal adjoint, the continuum counterpart of a matrix transpose, $B^\ast=-\rho^{-1/2}D\bm R_K^\trans$ on compatible fields. In particular the divergence acts on the reconstructed stress, including its material factor. With $\bm q=(\qv^\trans,\qs^\trans)^\trans$ denoting the stacked fields,
\begin{equation}
 \dot{\bm q}=K\bm q,\qquad
 K=\begin{bmatrix}0&-B^\ast\\B&0\end{bmatrix},
 \qquad \mathrm i\dot{\bm q}=H\bm q,\quad H=\mathrm i K .
\end{equation}
The skew pairing in $K$ gives the Schr\"odinger form with a formally Hermitian $H$. We now construct the discrete blocks so that their power contributions cancel exactly.

\section{Energy-preserving coupling of components at different grid points}
\label{sec:staggered-mechanics}
\subsection{A normal--shear coupling across a grain boundary}
\begin{figure}[!htbp]
\centering
\includegraphics[width=0.82\textwidth]{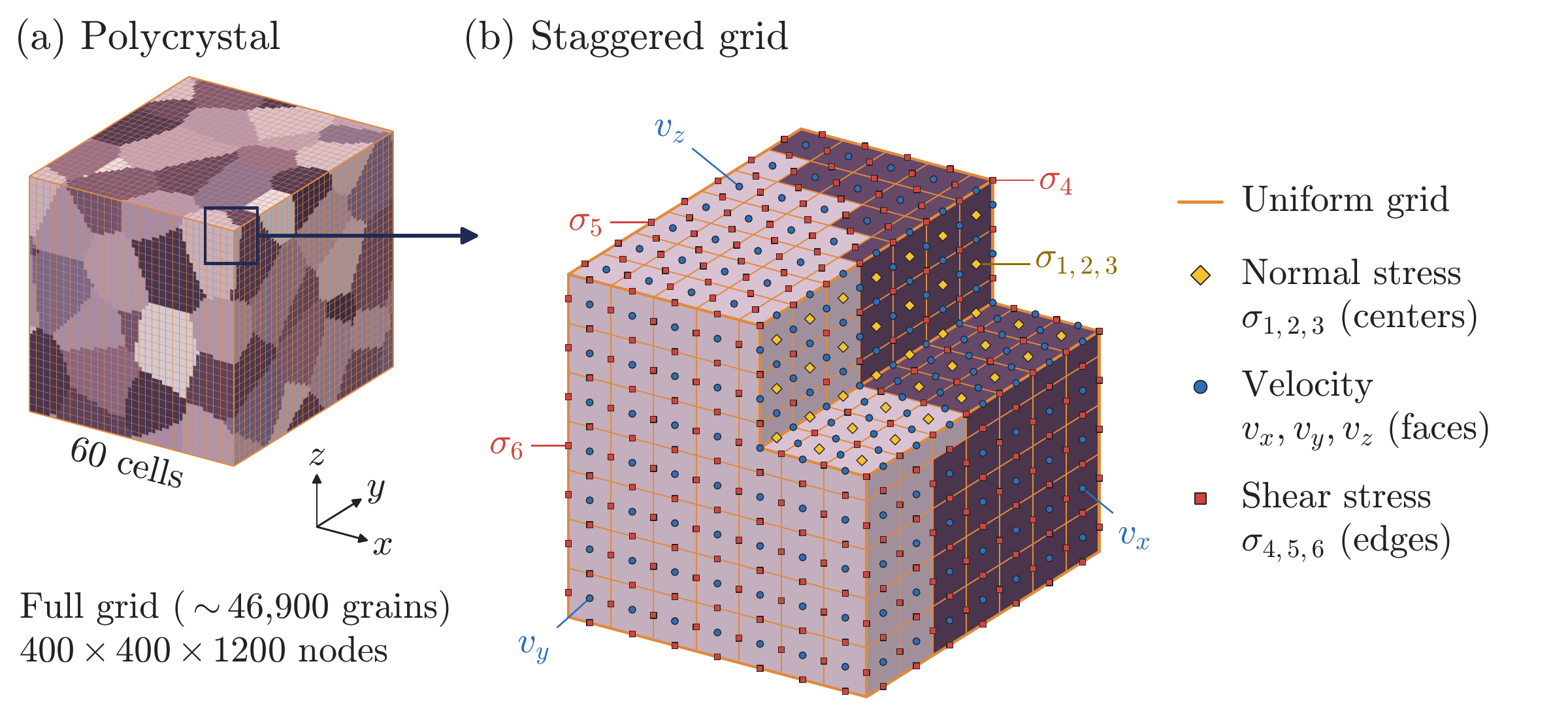}\\[2pt]
\includegraphics[width=\textwidth]{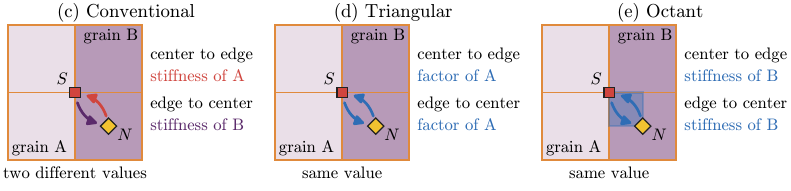}
\caption{(a) A 60-cell-wide crop of the first grain map. The counts below the crop refer to the full model. (b) The cutaway exposes the cell centers, faces and edges of the same staggered grid. Colors of the grains identify orientation domains. (c)--(e) Link between a cell center $N$ in grain B and an edge $S$ assigned to grain A, drawn in a plane normal to the edge. The conventional (unpaired) coupling uses a different stiffness in each direction. The triangular and octant couplings use the same value both ways. The shaded square is the octant containing both points.}
\label{fig:method}
\end{figure}

Each cubic voxel of side $h$ carries one crystal orientation. The three velocities lie on faces normal to their respective axes. Normal stresses share the center, and the $yz$, $xz$ and $xy$ stresses occupy edges parallel to $x$, $y$ and $z$, respectively (Fig.~\ref{fig:method}). Centered differences of velocities give the Kelvin strain rates on these same stress grids. In the interior,
\begin{equation}
 D_{a,h}f(\bm x)=\frac{f(\bm x+\tfrac h2\bm e_a)-f(\bm x-\tfrac h2\bm e_a)}{h}.
 \label{eq:staggered-difference}
\end{equation}

The discrete symmetric gradient $\widehat{\bm G}_h$ maps the three face velocities to six Kelvin strain rates. In the order $xx,yy,zz,yz,xz,xy$, these are
\begin{equation}
 \bm d=\widehat{\bm G}_h\vvec_h=
 \begin{bmatrix}
 D_{x,h}v_x\\
 D_{y,h}v_y\\
 D_{z,h}v_z\\
 (D_{z,h}v_y+D_{y,h}v_z)/\sqrt{2}\\
 (D_{z,h}v_x+D_{x,h}v_z)/\sqrt{2}\\
 (D_{y,h}v_x+D_{x,h}v_y)/\sqrt{2}
 \end{bmatrix}.
 \label{eq:kelvin-grid-rate}
\end{equation}
The first three rates lie at cell centers and the last three on edges. To evaluate the contribution of rate $d_j$ to stress component $i$, let $P_{ij}$ transfer $d_j$ to the grid of $i$. For the second-order interior stencil,
\begin{equation}
 (P_{ij}d_j)(\bm x)=
 \begin{cases}
 d_j(\bm x), & \text{if the components share grid points},\\[3pt]
 \displaystyle\frac14\sum_{k=1}^4 d_j(\bm x_k), & \text{if the grids are offset},
 \end{cases}
 \label{eq:component-transfer}
\end{equation}
where $\bm x_k$ are the four nearest points on grid $j$ surrounding $\bm x$ on grid $i$. In particular, $P_{ii}$ leaves each component on its own grid.

In the unpaired coupling \citep{Igel1995}, each stress component uses the stiffness of the grain at the point where that stress is stored. Applying this stiffness to the interpolated strain rates gives
\begin{equation}
 \dot{\sigma}_{h,i}(\bm x)=
 \sum_{j=1}^{6} (C_K)_{ij}(\bm x)(P_{ij}d_j)(\bm x),
 \qquad i=1,\ldots,6.
 \label{eq:unpaired-update}
\end{equation}
Figure~\ref{fig:method}c shows how this can fail. The normal stress at the cell center $N$ depends on the shear strain rate at the edge $S$ through the stiffness of grain B. The shear stress at $S$ depends on the normal strain rate at $N$ through the stiffness of grain A. Both links carry the same interpolation weight (Supplement~S1.3), so they match inside a grain. Across a grain boundary the two stiffnesses can differ. The discrete constitutive matrix, which collects all such links, then loses its symmetry even though the stiffness of each grain is symmetric. Since this loss of symmetry alone does not imply instability, we test for growing modes on the grain maps in Section~\ref{sec:energy-verification}. The two couplings below use one value in both directions (Fig.~\ref{fig:method}d,e).

\subsection{Triangular coupling}
\label{sec:triangular}
Let $\Delta V_i(\bm x)$ denote the volume represented by stress component $i$ at $\bm x$. These volumes form the diagonal of $\bm W_\sigma$, and the velocity volumes form the diagonal of $\bm W_v$. An interior sample represents $h^3$. Each outer face through a sample halves its volume. We eliminate constrained components before constructing the operators. The velocity mass matrix is $\bm M_v=\rho\bm W_v$.

For each grain, factor the compliance $\Sk=\Ck^{-1}$ as $\Sk=\bm L_K\bm L_K^\trans$ with positive Cholesky diagonal and set $\bm R_K=\bm L_K^{-1}$. Then $\Ck=\bm R_K^\trans\bm R_K$. We now interpolate within the triangular factor using Eq.~\eqref{eq:component-transfer}. When several cells share an edge, we use the grain in the cell with the lowest index along each transverse axis. At an outer boundary we use the adjacent cell inside the domain. Define the transfer on a Kelvin strain-rate field $\bm d$ by
\begin{equation}
 (\bm T_h\bm d)_i(\bm x)=
 \sqrt{\Delta V_i(\bm x)}\sum_{j\le i}(R_K)_{ij}(\bm x)(P_{ij}d_j)(\bm x),
 \label{eq:material-factor-action}
\end{equation}
The square root ensures that squaring the transfer output weights each contribution by its volume. Supplement~S1 lists the blocks and individual stencils.

The adjoint $\bm T_h^*=\bm W_\sigma^{-1}\bm T_h^\trans$ sends each contribution back along the same links with the same coefficients. Applying it gives the stress update that replaces Eq.~\eqref{eq:unpaired-update},
\begin{equation}
 \dot{\bm\sigma}_h=\bm T_h^*\bm T_h\bm d=\bm C_h\bm d,
 \qquad \bm C_h=\bm T_h^*\bm T_h,\quad \bm S_h=\bm C_h^{-1}.
 \label{eq:material-factor}
\end{equation}
We call this the triangular coupling. For the pair $N$ and $S$ of Fig.~\ref{fig:method}d, both directions now use the same coefficient, taken from the triangular factor at the edge.

The triangular factor $\bm T_h$ has a positive diagonal and is therefore invertible even if an interpolation has a null space. For any two discrete Kelvin strain fields $\bm{\varepsilon}_h$ and $\bm{\eta}_h$ on the unconstrained grid, Eq.~\eqref{eq:material-factor} gives
\begin{equation}
 \bm{\varepsilon}_h^\trans\bm W_\sigma\bm C_h\bm{\eta}_h
 =(\bm T_h\bm{\varepsilon}_h)^\trans(\bm T_h\bm{\eta}_h),\qquad
 \bm{\varepsilon}_h^\trans\bm W_\sigma\bm C_h\bm{\varepsilon}_h
 =\|\bm T_h\bm{\varepsilon}_h\|_2^2>0
 \label{eq:positive-energy}
\end{equation}
for $\bm{\varepsilon}_h\ne0$. Interchanging the fields leaves the first identity unchanged, so $\bm C_h$ is self-adjoint in the volume-weighted inner product. The second identity shows that every nonzero strain field stores positive elastic energy. This holds for any arrangement of grains and any stiffness contrast, and it covers the fourth-order interpolation as well. The stored energy also stays between fixed multiples of the squared strain norm, which depend only on the grain stiffnesses and the interpolation weights (Supplement~S1.6). Refinement therefore cannot drive the smallest stiffness of $\bm C_h$ to zero.

Keeping each diagonal term on its own grid is essential. If all six rates were first averaged to cell centers, a shear pattern that alternates from edge to edge would average to zero and store no energy. Interpolating only the off-diagonal entries of the stiffness itself also keeps the diagonal in place, but it is positive definite only under conditions on the material or mesh \citep{OReilly2020}. The averages are second-order accurate for smooth fields within a grain. Section~\ref{sec:verification} tests their accuracy at interfaces.

\subsection{Octant coupling}
\label{sec:octant}
The second coupling adds up the elastic energy over small pieces of each cell. Divide each cell into eight octants of volume $h^3/8$. Each octant lies in a single grain and touches one sample of each of the six strain components. Collect these six samples in $\bm{\varepsilon}_o$ and apply the stiffness of that grain. Summing over all octants gives
\begin{equation}
 \bm{\varepsilon}_h^\trans\bm W_\sigma\bm C_h^{\rm oct}\bm{\varepsilon}_h=\sum_{\rm cells}\,\sum_{o=1}^{8}\frac{h^3}{8}\,\bm{\varepsilon}_o^\trans\Ck\bm{\varepsilon}_o>0
 \label{eq:octant}
\end{equation}
for $\bm{\varepsilon}_h\ne0$. Each term is symmetric and positive because $\Ck$ is, so $\bm C_h^{\rm oct}$ is self-adjoint and positive definite for any arrangement of grains. In the resulting stress update, each center--edge pair uses the stiffness of the cell that contains both points (Fig.~\ref{fig:method}e), and each shear diagonal uses the average over the four adjoining cells. In a single crystal it equals the unpaired coupling. This is the discretization implemented for static homogenization in the code of \citet{Ospald2019}, which we reproduce to rounding error, and it is the elastic counterpart of the corner average of \citet{Werner2013}. We have not found an earlier use in elastodynamics.

The two couplings share the velocity update and time stepping below. They differ in how the energy is written as a sum of squares. The eight octants of a cell share 15 strain samples, three at the center and one on each of the 12 edges, so the octant energy is a sum of 15 squares per cell. The triangular factor needs only one value per stress component, so its energy variables occupy the same nine fields as velocity and stress. We therefore advance the octant coupling in velocity and stress.

\subsection{Velocity update and boundary work}
The stress differences supply the force per unit volume at each velocity face. Let $\widehat{\bm D}_h^0$ denote the discrete divergence with zero applied traction. In the interior, the three velocity components satisfy
\begin{equation}
 \rho\dot{\vvec}_h=\widehat{\bm D}_h^0\bm\sigma_h=
 \begin{bmatrix}
 D_{x,h}\sigma_{h,1}+(D_{y,h}\sigma_{h,6}+D_{z,h}\sigma_{h,5})/\sqrt{2}\\
 D_{y,h}\sigma_{h,2}+(D_{x,h}\sigma_{h,6}+D_{z,h}\sigma_{h,4})/\sqrt{2}\\
 D_{z,h}\sigma_{h,3}+(D_{x,h}\sigma_{h,5}+D_{y,h}\sigma_{h,4})/\sqrt{2}
 \end{bmatrix}.
 \label{eq:interior-momentum}
\end{equation}
Each row acts at the face storing the corresponding velocity. Division by $\sqrt{2}$ recovers the physical shear stresses from their Kelvin components. The stress differences already lie on the velocity grids, so this step requires no material interpolation.

On the lateral symmetry planes the normal velocity vanishes. Boundary shear stresses vanish on all faces. Both end faces advance the normal velocity over a half cell, using the prescribed normal stress $p(t)$ at $z_{\min}$ and zero at $z_{\max}$. In each coordinate, summing the centered differences against the opposing field cancels interior terms in pairs. The half volume cancels the factor of two in an end-face difference. The resulting summation-by-parts identity for zero load is
\begin{equation}
 \widehat{\bm G}_h=-\bm W_\sigma^{-1}(\widehat{\bm D}_h^0)^\trans\bm W_v .
 \label{eq:weighted-gradient-divergence}
\end{equation}
Let $\bm b_\Gamma$ have entries $-h^2$ on the loaded normal velocities and zero elsewhere. The sign follows from the outward normal. The semidiscrete equations are
\begin{equation}
 \bm M_v\dot{\vvec}_h=\bm W_v\widehat{\bm D}_h^0\bm\sigma_h+\bm b_\Gamma p,\qquad
 \dot{\bm\sigma}_h=\bm C_h\widehat{\bm G}_h\vvec_h .
 \label{eq:physical-semidiscrete}
\end{equation}
Multiplying by velocity and compliance-weighted stress, respectively, cancels internal power and leaves
\begin{equation}
 E_h=\tfrac12(\vvec_h^\trans\bm M_v\vvec_h+\bm\sigma_h^\trans\bm W_\sigma\bm S_h\bm\sigma_h),
 \quad\dot E_h=-p(t)h^2\sum_{i,j}v_z(i,j,z_{\min}).
 \label{eq:discrete-sbp-main}
\end{equation}
As in the continuum, absorb the factors into the fields, now including the quadrature weights,
\begin{equation}
 \qv=\bm M_v^{1/2}\vvec_h,\qquad \qs=\bm T_h^{-\trans}\bm W_\sigma\bm\sigma_h,\qquad
 E_h=\tfrac12(\|\qv\|_2^2+\|\qs\|_2^2).
 \label{eq:discrete-energy-variables}
\end{equation}
Substitution gives the discrete counterpart of the continuum generator,
\begin{equation}
 \dot{\bm q}=\Kmat\bm q+\bm f_\Gamma p,\qquad
 \Kmat=\begin{bmatrix}0&\Aop\\-\Aop^\trans&0\end{bmatrix},
 \qquad -\Aop^\trans=\bm T_h\widehat{\bm G}_h\bm M_v^{-1/2}.
 \label{eq:skew-system}
\end{equation}
Here $\bm f_{\Gamma,v}=\bm M_v^{-1/2}\bm b_\Gamma$ and $\bm f_{\Gamma,\sigma}=0$. Thus $\Kmat^\trans=-\Kmat$ including the traction rows. Applying these blocks requires only local differences and transfers. Physical stress is recovered by $\bm T_h^*\qs$.

\subsection{Explicit time stepping}
\label{sec:explicit-time}
The explicit second-order scheme stores stress at $n\Delta t$ and velocity at $(n+\tfrac12)\Delta t$. Starting from rest, we first advance velocity using the current stress and applied load $p_n=p(n\Delta t)$, and then use the updated velocity to advance stress. In the energy coordinates of Eq.~\eqref{eq:discrete-energy-variables}, one step is
\begin{align}
\qv^{n+1/2}&=\qv^{n-1/2}+\Delta t\left(\Aop\qs^n+\bm f_{\Gamma,v}p_n\right),\label{eq:time-step-v}\\
\qs^{n+1}&=\qs^n-\Delta t\,\Aop^{\trans}\qv^{n+1/2}.\label{eq:time-step-s}
\end{align}
Supplement~S2 gives the same step in velocity and stress, the form used with the octant coupling.

The two squared norms now refer to different times. The conserved quantity after loading includes a cross term \citep{Cohen2002},
\begin{equation}
I_h^n=\tfrac12\norm{\qv^{n-1/2}}_2^2+\tfrac12\norm{\qs^n}_2^2+
\underbrace{\tfrac{\Delta t}{2}(\qv^{n-1/2})^{\trans}\Aop\qs^n}_{\text{cross term}}.
\label{eq:time-step-invariant}
\end{equation}

During loading the same update gives
\begin{equation}
I_h^{n+1}-I_h^n=\frac{\Delta t}{2}p_n
\left(\qv^{n+1/2}+\qv^{n-1/2}\right)^{\trans}\bm f_{\Gamma,v}.
\label{eq:time-step-work-step}
\end{equation}

The right side is the work of the prescribed traction at the mean of the adjacent velocities. After loading, conservation bounds the fields when
\begin{equation}
 \omega_{\max}\Delta t<2,\qquad \omega_{\max}=\sigma_{\max}(\Aop).
 \label{eq:explicit-stability}
\end{equation}
The limit uses the operator of the whole grain map. Supplement~S2 derives the invariant and its positivity bound, and Supplement~S3 gives the corresponding limits for uniform media.

\section{Verification and accuracy}
\label{sec:verification}
\subsection{Growing modes and boundary work}
\label{sec:energy-verification}
The unpaired coupling is unstable on grain maps of all three metals, and the triangular coupling is not. We compared the two with the differences, grain assignments and interpolation weights fixed. On subdomains of $8^3$--$16^3$ cells containing 2--17 grains, the unpaired operator had eigenvalues with positive real parts. These correspond to modes that grow exponentially even before time discretization. The largest observed growth rates, divided by the largest angular frequency, were $3\times10^{-4}$ in aluminum, $1.5\times10^{-3}$ in iron and $5\times10^{-3}$ in lithium. The eigenvalues of the triangular operator were purely imaginary to numerical precision, so its modes oscillate without growing.

\begin{figure}[!htbp]
\centering
\includegraphics[width=\textwidth]{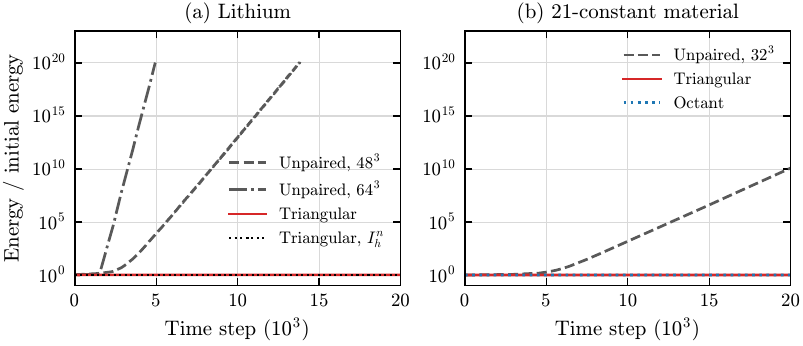}
\caption{Free evolution after a smooth initial pulse. (a) Two lithium grain maps. The energy is kinetic plus elastic, using grain compliance, and the dotted curve is the modified energy $I_h^n$. The triangular curves of the two maps overlap, so only $48^3$ is drawn. (b) The 21-constant material on a $32^3$ crop, where the triangular and octant curves overlap. The energy there uses the accumulated strain (Supplement~S10).}
\label{fig:unpaired-energy}
\end{figure}

Figure~\ref{fig:unpaired-energy}a follows the energy in time at $c_{\max}\Delta t/h=0.3$ in double precision, with $c_{\max}$ the maximum crystal speed. To treat both couplings alike, we compute the elastic energy from the interpolated stresses and the local grain compliance (Supplement~S6.5). This measure is not the exact discrete energy, but the eigenvalues above establish the instability independently of it. The unpaired energy grew by a factor of $10^{20}$ in about 14,000 steps on the $48^3$ lithium crop (86 grains) and 5,000 steps on the $64^3$ crop (156 grains). The production runs in lithium take 10,241 steps on a far larger map. Halving the step preserved the growth rate per unit time, consistent with a spatial instability. With the triangular coupling the same measure stayed between 1.00 and 1.06 times its initial value, and the modified energy $I_h$ varied by at most $4.4\times10^{-16}$ of its initial value over 20,000 steps.

The cubic metals have three independent elastic constants. For the most general case we used a crystal with 21 \citep{Brown2016}, which we call the 21-constant material. We assigned random orientations to a $32^3$ crop with 33 grains and repeated the free evolution in double precision (Fig.~\ref{fig:unpaired-energy}b). In 20,000 steps the unpaired energy grew by a factor of $1.2\times10^{10}$. The triangular and octant couplings both conserved their modified energy to within $5\times10^{-16}$, and neither had a growing mode on the $8^3$ and $10^3$ crops where the unpaired operator did.

With applied traction, the change in $I_h$ should equal the work done at the boundary. For an aluminum polycrystal at 5 MHz the two agreed to within $1.45\times10^{-8}$ of the final work in energy coordinates and $4.13\times10^{-7}$ in velocity and stress, both at the level of rounding error (Supplement~S6.5). Across all bands and metals the two forms gave the same attenuation and velocity to within a relative difference of $2\times10^{-7}$. We therefore report one set of triangular results.

\subsection{Phase velocity in a single crystal and scattering at a grain boundary}
\label{sec:wave-accuracy}
We tested the triangular coupling in single crystals of iron and lithium. For each of 200 propagation directions, we computed the phase velocities of three plane waves (one mainly longitudinal and two mainly shear) directly from the grid equations, without time stepping. In a uniform crystal, the stiffness, the density and the direction of travel determine the exact speeds of these three waves (the Christoffel equation). We compared the computed velocities with these exact values. The largest relative error over all modes, directions and crystal orientations fell from 3.3\% at 10 cells per wavelength to 0.85\% at 20.

Next we sent a longitudinal pulse perpendicular to the boundary between two lithium grains. We chose orientations that produced only longitudinal waves. As resolution increased from 8 to 32 cells per wavelength, the median error in reflected stress amplitude fell from 6.4\% to 0.75\% and in transmitted amplitude from 7.8\% to 0.11\%.

For a second pair of orientations, the incident longitudinal wave also generated shear waves at the boundary. Halving the grid spacing then reduced amplitude errors about fourfold but phase errors only twofold (Supplement~S4). This first-order phase error helps explain why phase velocities in polycrystals converge more slowly than in single crystals.

\subsection{Comparison of the two stable couplings}
\label{sec:coupling-comparison}
Each coupling is more accurate in some tests: the triangular one mainly for wave speed, and the octant one for attenuation on coarse grids. The two use the same fields, differences and time step, so their comparison isolates the material law. Table~\ref{tab:couplings} summarizes tests on single crystals, pairs of grains (bicrystals) and polycrystals, and Supplement~S10 describes each test. Both couplings are stable, and their critical time steps differ by at most 5\% on the subdomains tested.
\begin{table}[!htbp]
\centering
\small
\caption{Errors of the two stable couplings at equal resolution (\%). Ranges span the grain maps. Cells are counted per wavelength, longitudinal for attenuation and phase velocity and the shortest shear for the bicrystals (16 cells). Attenuation and velocity errors refer to the common limit of the two couplings. Single-crystal entries give the median over 500 orientations of the largest phase-velocity error across three modes and 200 directions. Bicrystal entries are medians over about 100 grain pairs of the largest error in six complex scattering coefficients.}
\label{tab:couplings}
\begin{tabular}{>{\raggedright\arraybackslash}p{0.49\textwidth}lrr}
\toprule
Test & Material & Triangular & Octant \\
\midrule
Crystal phase velocity, 10 cells & Iron & 2.2 & 1.9 \\
 & Lithium & 3.2 & 6.6 \\
Bicrystal scattering, 40$^\circ$ incidence & Iron & 1.9 & 0.4 \\
 & Lithium & 3.0 & 0.9 \\
Static stiffness, 4 cells per voxel edge & Lithium & 0.8 & 2.0--2.2 \\
Attenuation, 10 cells & Iron & 16.8 & 1.5 \\
 & Lithium & 17--27 & 9--11 \\
 & 21-constant & 16--18 & 3.8--6.0 \\
Attenuation, 40 cells & Iron & 1.0 & 0.5 \\
 & Lithium & 0.5--1.1 & 2.1--2.9 \\
 & 21-constant & 0.7--1.2 & 0.2--0.7 \\
Phase velocity, 20 cells & Iron & 0.08 & 0.23 \\
 & Lithium & 0.37--0.46 & 0.91--0.93 \\
 & 21-constant & 0.06--0.12 & 0.74--0.78 \\
\bottomrule
\end{tabular}
\end{table}

At a single grain boundary, the octant coupling predicted reflection and transmission more accurately at all three angles of incidence, mainly because its phase errors are smaller. In lithium, the triangular coupling reduced the error in static stiffness by a factor of about three and the maximum phase-velocity error in single crystals by a factor of two.

\begin{figure}[!htbp]
\centering
\includegraphics[width=\textwidth]{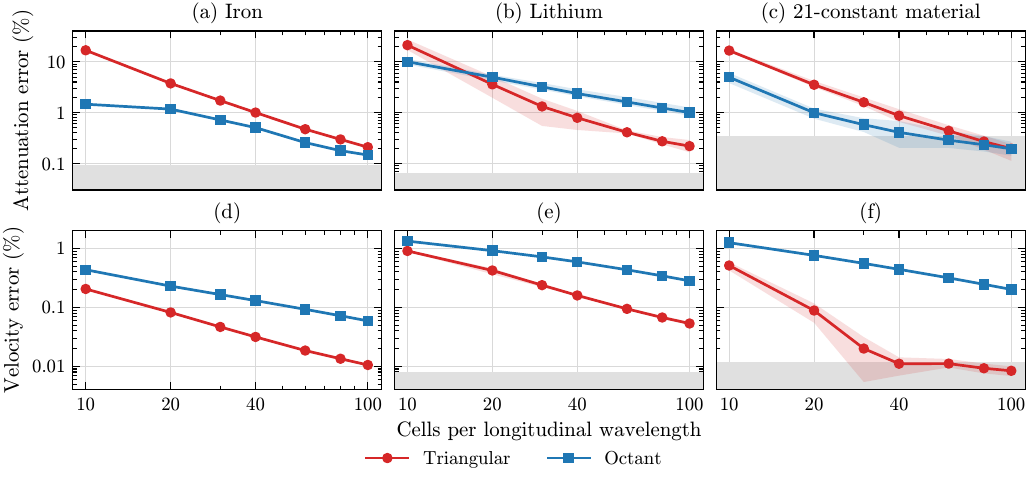}
\caption{Median errors of attenuation (a--c) and dispersion-corrected phase velocity (d--f) on fixed grain maps, relative to the common limit of the two couplings: one map in iron and three in each of the other materials. Symbols show the mean across maps and shading shows the range. The gray band marks errors smaller than the uncertainty in the extrapolated limit.}
\label{fig:couplings}
\end{figure}

Figure~\ref{fig:couplings} compares the two in coherent propagation on fixed grain maps refined to 100 cells per longitudinal wavelength. The difference in phase velocity decreases approximately in proportion to $h$ (observed orders 0.8--1.0), consistent with the interface test in Section~4.2. Both couplings therefore appear to approach the same limit. We estimate it by fitting a separate quadratic in $h$ to each coupling with a shared value at $h=0$, and we measure errors from that value. The ranking of the couplings does not depend on this choice. Seven other references, including separate limits for each coupling, give the same ranking at every resolution, except for attenuation in the 21-constant material above 40 cells, where the difference is within the uncertainty of the limit (Supplement~S10).

For phase velocity, the triangular error is smaller at every resolution on every map, by factors of 1.4--3.1 at 10 cells and 2.0--14 at 20 cells. This agrees with the static test, because the speed of long waves follows from the effective stiffness. For attenuation, the octant error is smaller at 10 cells on every map. It remains smaller at every resolution in iron and up to 40 cells in the 21-constant material. In lithium, which has the largest stiffness contrast, the errors are similar at 20 cells on two of the three maps, and from 30 cells the triangular error is smaller by factors of 1.8--7.6.

We therefore favor the octant coupling for attenuation on coarse grids, and the triangular coupling for phase velocity, effective stiffness and attenuation in well-resolved lithium. The octant solver also needs about half the memory (Section~\ref{sec:cost}). The triangular coupling extends to fourth order, and its square factor gives the Hermitian generator $\mathrm i\Kmat$ on nine components per cell, the form used by quantum algorithms for elastic waves \citep{SchadeWave,Xu2026,Nakanishi2026}. We use the triangular results as the primary set. Because the production grids span both coarse and fine resolution (Table~\ref{tab:grid-source-settings}), we ran every case with both couplings.

\subsection{Resolution of coherent amplitude and phase}
\label{sec:refinement}
Agreement between methods and a small phase error do not by themselves establish an accurate attenuation. We tested this on a single iron geometry at 5 MHz, a $40\times40\times120$ base map refined by repeating its voxels, with finite elements and with second- and fourth-order differences (Supplement~S5). The fourth-order variant changes the interior differences and interpolation together and uses matching second-order formulas at the boundaries (Supplement~S3).

At 10 and 20 longitudinal cells per wavelength, raising the spatial order from two to four reduced the uncorrected phase-velocity error by factors of 22--24. Most of the improvement comes from reducing the phase error that the grid introduces even in a homogeneous solid. We correct for this error at both orders (Section~\ref{sec:estimator}). After correction the velocity error fell by a factor of about 1.5, close to the factors of 1.7--1.8 for attenuation. The remaining errors differ in size. At 20 cells the second-order velocity error is 0.08\% while the attenuation error is 3.7\%. Above 20 cells per wavelength, finite elements and the second-order grid differed in attenuation by less than 0.4\% even while both changed with refinement. The two methods can therefore agree at a fixed spacing while both overestimate attenuation.

\FloatBarrier
\section{Simulation setup and measurement}
\label{sec:configuration}

\subsection{Materials and microstructures}
\label{sec:materials}

\begin{table}[!htbp]
\caption{Cubic single-crystal constants, Zener ratio $A$, squared stiffness contrast, and reference longitudinal velocity. The sample Voigt velocity $V_{0L}$ is used to normalize phase velocity. The single-crystal constants and densities are those used by \citet{Roy2025}. The aluminum and lithium values are also those of \citet{VanPamel2018} and \citet{Huang2022}.}
\label{tab:materials}
\centering
\small
\begin{tabular}{lrrrrrrr}
\toprule
Metal & $c_{11}$ & $c_{12}$ & $c_{44}$ & $A$ & $(\nu/C^{\circ}_{11})^2$ & $\rho$ & $V_{0L}$ \\
 & \multicolumn{3}{c}{(GPa)} & & & (kg m$^{-3}$) & (m s$^{-1}$) \\
\midrule
Aluminum & 103.4 & 57.1 & 28.6 & 1.24 & 0.0102 & 2700 & 6324.7 \\
Iron & 219.2 & 136.8 & 109.2 & 2.65 & 0.247 & 7860 & 5932.9 \\
Lithium & 13.4 & 11.3 & 9.6 & 9.14 & 0.714 & 534 & 6214.9 \\
\bottomrule
\end{tabular}
\end{table}

Each of the 15 grain maps generated with DREAM.3D \citep{Groeber2014} contains 46,881--46,909 grains of mean equivalent-sphere diameter $19.6h$. We retain the geometry and orientations in grid coordinates across metals and solvers. Lithium uses approximately half the physical spacing of the other metals. The tabulated Zener ratio is $A=2c_{44}/(c_{11}-c_{12})$ \citep{Ledbetter2006}. We measure the departure from isotropic stiffness in a cubic crystal by $\nu=c_{11}-c_{12}-2c_{44}$ and define the Voigt longitudinal modulus for randomly oriented grains as $C^\circ_{11}=c_{11}-2\nu/5$.

Table~\ref{tab:materials} lists the constants used to rotate each cubic stiffness into the grid axes. The reference speed $V_{0L}$ is the longitudinal speed of the stiffness averaged over all cells of a map (the Voigt average), averaged over the maps. The maps slightly favor certain grain orientations, which raises this speed by at most 0.95\% over the value for random orientations (Supplement~S6). We use the sample speed to normalize simulations and the random-orientation speed for theory.

The grain correlation $W(r)$ is the probability that two points a distance $r$ apart share a grain. We measured it on the maps and represent it by a 16-term exponential series for the theory. Its integral length is $7.39h$. We scale frequency and attenuation by the mean distance $a=11.79h$ between successive grain boundaries along the propagation axis (Supplement~S6).
\subsection{Loading and resolution}
\label{sec:grid-source}
\begin{table}[!htbp]
\caption{Grid and source settings. The wave speed $c_{\max}$ and axial Courant number $C_{\mathrm{ax}}$ are defined below. The Courant values apply to the second-order staggered runs at nominal $C_{\mathrm{nom}}=0.3$. Resolution values are approximate.}
\label{tab:grid-source-settings}
\centering
\small
\begin{tabular}{lccc}
\toprule
Setting & Aluminum & Iron & Lithium \\
\midrule
Grid spacing $h$ ($\mu$m) & 31.62 & 29.66 & 15.54 \\
Traction amplitude (MPa) & 1 & 1 & 10 \\
Maximum crystal speed $c_{\max}$ (m/s) & 6402 & 6279 & 6815 \\
Axial Courant number $C_{\mathrm{ax}}$ & 0.296 & 0.283 & 0.274 \\
\bottomrule
\end{tabular}

\medskip
\begin{tabular}{c*{5}{>{\centering\arraybackslash}p{3.2em}}}
\toprule
& \multicolumn{2}{c}{Longitudinal} & \multicolumn{3}{c}{Shear} \\
& \multicolumn{2}{c}{cells per wavelength} & \multicolumn{3}{c}{cells per wavelength} \\
\cmidrule(lr){2-3}\cmidrule(lr){4-6}
Frequency (MHz) & Al, Fe & Li & Al & Fe & Li \\
\midrule
5 & 40 & 80 & 20 & 22 & 44 \\
10 & 20 & 40 & 10 & 11 & 22 \\
15 & 13 & 27 & 7 & 7 & 15 \\
20 & 10 & 20 & 5 & 5 & 11 \\
\bottomrule
\end{tabular}
\end{table}

The $399\times399\times1199$ cells span 6--13 mm laterally and 19--38 mm axially. The lower face carries a five-period sinusoidal normal stress with Gaussian standard deviation $1/(2f_0)$ at center frequency $f_0$. The opposite face is free and the lateral faces are symmetry planes. We set the time step with the nominal Courant number $C_{\rm nom}=c_{\max}\Delta t/h\simeq0.3$, the fraction of a cell that the fastest wave crosses in one step. The axial value $C_{\rm ax}=V_{0L}\Delta t/h$ controls the phase correction. Table~\ref{tab:grid-source-settings} uses Voigt speeds for resolution. Along the slowest shear directions the 20 MHz wave can span only 4--5 cells.

\subsection{Coherent attenuation and phase velocity}
\label{sec:estimator}
At 10, 30, 50, 70 and 90\% of the specimen depth, we average the normal stress $\sigma_{zz}$ over each receiver plane and then average the resulting traces over the 15 maps. We compare the coherent pulses at the near (30\%) and far (70\%) planes. Their amplitude ratio gives the attenuation per unit distance, and their phase difference gives the phase velocity.

We isolate the pulse in each mean trace $\bar s_N,\bar s_F$ with time windows $w_N,w_F$ (Supplement~S6). From the ratio $H$ of the Fourier transforms and its unwrapped phase $\phi=\arg H$, the attenuation coefficient $\alpha_L$ and uncorrected phase velocity $V_{\rm raw}$ for receiver separation $\Delta z$ are
\begin{equation}
 H(f)=\frac{\mathcal F[w_F\bar s_F]}{\mathcal F[w_N\bar s_N]},\quad
 \alpha_L=-\frac{\ln|H|}{\Delta z},\quad
 V_{\rm raw}=\frac{2\pi f\Delta z}{|\phi|}.
 \label{eq:attenuation}
\end{equation}
The receiver spacing $\Delta z$ is $480h$ for the staggered grid and finite elements and $482h$ for pure stress. Even in a uniform solid, the grid changes the wave speed slightly (numerical dispersion). We correct the phase velocity for this error and apply no correction to attenuation. For second-order differences, with $S=V_{0L}/(fh)$,
\begin{equation}
 V_L=V_{\rm raw}(1+\epsilon_{\rm FD}),\qquad
 \epsilon_{\rm FD}=\frac{S}{\pi}\arcsin\left[\frac{\sin(\pi C_{\rm ax}/S)}{C_{\rm ax}}\right]-1 .
 \label{eq:fd-correction}
\end{equation}
Supplement~S7 checks the correction with fourth-order differences. To estimate the variation between maps, we repeat the calculation omitting one map at a time (a jackknife) and report 95\% intervals. Comparisons between methods omit the same map from both. Supplement~S6 assesses sensitivity to the receiver windows and residual incoherent power separately.

The amplitude decays exponentially with depth. Near each band center, the attenuation from either half of the path is within 3.2\% of the value from the full path for both couplings. Where neighboring source bands overlap, their velocities agree to within 0.13\%, which confirms that the phase is unwrapped correctly.

\subsection{Reference calculations}
\label{sec:reference-solvers}
The finite element solver POGO uses one eight-node brick per voxel, reduced integration, hourglass control of 0.05 and explicit central differences \citep{Huthwaite2014}. Its velocity correction uses the measured homogeneous speed. The pure-stress method stores all six stresses at the same point and updates them from two successive time levels \citep{Kube2021,Bahreman2026} with $C_{\rm ax}=0.3$. The three methods share the voxel maps but differ in interface treatment and time stepping. Supplement~S6 details the comparisons.

\FloatBarrier
\section{Coherent propagation on shared grain maps}
\label{sec:physical-results}
\subsection{Effect of the grain correlation}
\label{sec:attenuation-contrast}
\begin{figure}[!htbp]
\centering
\includegraphics[width=\linewidth]{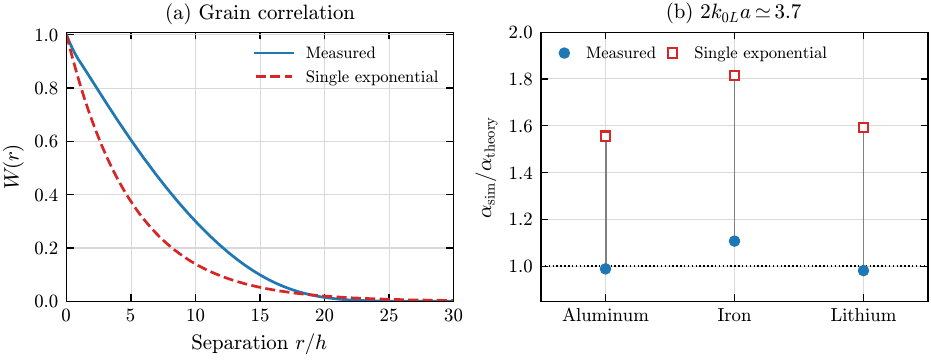}
\caption{(a) Direction-averaged grain correlation over 15 maps and the exponential supplied by the generator. (b) Simulated attenuation divided by the displacement relation for each input at the points in Table~\ref{tab:attenuation-contrast}. Unity denotes agreement. Both panels use archived data from the same 15 maps.}
\label{fig:corr}
\end{figure}

In aluminum and iron, at the wavelength compared in Fig.~\ref{fig:corr}, the grain correlation used in the theory matters more than the choice of theory. We compare the simulations with the displacement, reduced energy and full energy relations of \citet{Kube2026energy}, without fitting the propagation data (Fig.~\ref{fig:scattering}). All three use the Bourret approximation, which keeps only the lowest-order scattering term. The displacement relation expands stiffness fluctuations \citep{Stanke1984,Weaver1990}. The energy relations expand fluctuations of the stiffness square root. The full relation additionally resums the stress components of the self-energy, the operator that describes scattering in the averaged wave equation.

We plot $2\alpha_La$ against $2k_{0L}a$, with $k_{0L}=2\pi f/V_{0L}$ for the simulations and the corresponding random-orientation reference for theory. The generator of the grain maps supplies an exponential correlation, $e^{-r/(5.083h)}$, which gives a same-grain probability of 0.374 at $5h$, compared with 0.605 measured on the maps. Near $2k_{0L}a=3.7$, the simulated attenuation exceeds the unified prediction of \citet{Stanke1984} for this exponential by 56--81\%. With the measured correlation, the displacement relation differs by at most 11\% (Fig.~\ref{fig:corr}).

\subsection{Attenuation across metals and wavelengths}
At equal normalized wavelength, attenuation scales approximately with the squared stiffness contrast. Near $2k_{0L}a=3.7$ (5 MHz in aluminum and iron, 10 MHz in lithium), the iron and lithium attenuation ratios relative to aluminum differ from the contrast ratios by $+1.7\%$ and $-5.4\%$ (Table~\ref{tab:attenuation-contrast}). The displacement relation nearly reproduces the lithium ratio, and both energy relations overpredict it. This agreement with squared contrast is local in frequency. The lithium ratio rises to 90 at $2k_{0L}a=2.8$.
\begin{table}[!htbp]
\centering
\small
\caption{Attenuation and stiffness contrast near $2k_{0L}a=3.7$, at points near the source-band centers. All ratios use aluminum as the reference. The quoted uncertainties come from the 95\% jackknife intervals and are about 1.3\% of each simulated ratio. They describe variation across grain maps and exclude systematic errors.}
\label{tab:attenuation-contrast}
\begin{tabular}{p{0.49\textwidth}rrr}
\toprule
Quantity & Aluminum & Iron & Lithium \\
\midrule
Source frequency (MHz) & 5 & 5 & 10 \\
Normalized attenuation $2\alpha_L a$ & 0.00317 & 0.0775 & 0.209 \\
\addlinespace
Simulated attenuation ratio & 1 & $24.5\pm0.3$ & $66.0\pm0.9$ \\
Squared stiffness contrast ratio & 1 & 24.1 & 69.8 \\
Displacement relation, attenuation ratio & 1 & 21.8 & 66.5 \\
Reduced energy relation, attenuation ratio & 1 & 24.7 & 93.8 \\
Full energy relation, attenuation ratio & 1 & 24.0 & 86.9 \\
\bottomrule
\end{tabular}
\end{table}

\begin{figure}[!htbp]
\centering
\includegraphics[width=\textwidth]{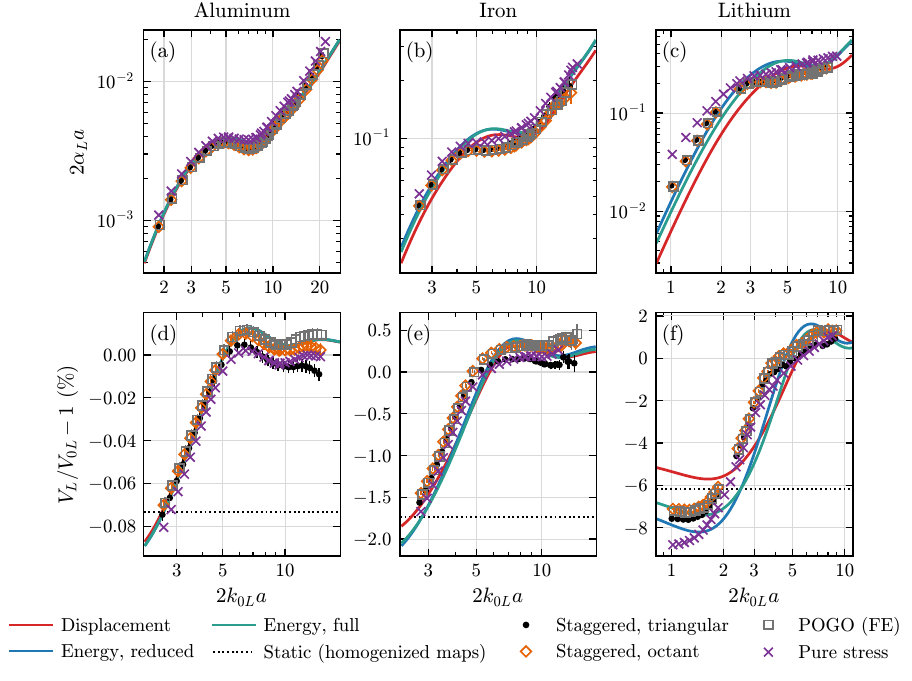}
\caption{Normalized coherent attenuation and phase velocity on 15 maps and three scattering predictions using the measured correlation. The staggered grid is shown with both couplings. Dotted lines show static FFT estimates. Bars are approximate 95\% map jackknife intervals, unavailable for some pure-stress traces and omitted for that method. Nearby bins are correlated. Small horizontal offsets separate symbols. Lithium velocity symbols are thinned. Velocities include homogeneous corrections. Attenuation is uncorrected.}
\label{fig:scattering}
\end{figure}

Results quoted for the staggered grid use the triangular coupling unless stated otherwise. In aluminum and iron, simulated attenuation lies within 15\% of the displacement and full energy relations at the 5 and 10 MHz band centers (Fig.~\ref{fig:scattering}). At 10 MHz it is 5--10\% below the displacement relation and 7--15\% below the full energy relation. The second- and fourth-order schemes agree within 2\% at 5 and 10 MHz. Coarse grids gave higher attenuation in the refinement tests, so refinement may widen this discrepancy. At 15 and 20 MHz the estimated resolution error of roughly 10--20\% is as large as the separation from theory, so those bands do not distinguish the relations (Supplements~S5 and S7).

In lithium the relations separate most clearly, and none matches the simulations at all wavelengths. In the 5 MHz band ($2k_{0L}a\simeq1.0$--1.9), simulated attenuation exceeds all three. It is 2.10--2.74 times the displacement relation, 1.44--1.75 times the full energy relation and 1.13--1.38 times the reduced energy relation. \citet{Kube2026energy} found the same pattern for the lithium finite-element results of \citet{Huang2022}. At 10 and 15 MHz ($2k_{0L}a\simeq2.6$--6) it lies below all three, by 2--16\% for the displacement relation, about 26\% for the full relation and 23--32\% for the reduced relation at the band centers.

\subsection{Phase velocity and the static limit}
\label{sec:long-wave}
At long wavelengths the phase velocity should approach the value set by the static stiffness. We computed this stiffness in two ways, by periodic homogenization using fast Fourier transforms (FFT) \citep{Lebensohn2001,Moulinec1998,Zeman2010} and by solving for equilibrium on the staggered grid under uniform end tractions. The FFT speeds lie 0.07, 1.74 and 6.19\% below $V_{0L}$ in aluminum, iron and lithium, and the staggered values 0.09, 1.88 and 6.52\%. The two calculations use different specimens and boundary conditions, which affect the apparent properties of finite volumes \citep{Huet1990,Brisard2013}, and their differences lie within the sampling error. Doubling the static resolution changes the lithium estimate by 0.03 percentage points (Supplement~S8).

Aluminum approaches the FFT-based speed to within 0.002 percentage points and iron approaches it from above. In lithium the lowest simulated velocities lie below the FFT-based estimate by 1.4 points for the staggered grid with the triangular coupling, 1.0 with the octant coupling, 1.0 for POGO and 2.6 for pure stress. A velocity that levels off within a finite band need not have reached the static limit. The full energy relation predicts a minimum of $-7.41\%$ near $2k_{0L}a=1.5$, 1.3 points below its own long-wave value, and lies within 0.8 points of the staggered results in the 5 MHz band. The minimum is consistent with the observed dispersion, although the corresponding attenuation still exceeds all three predictions.

\subsection{Numerical differences and uncertainty}
\label{sec:method-differences}
The choice of coupling changes the attenuation by at most 9.0\%. The octant value is lower, by 0.9, 1.0 and 2.8\% on average at 5 MHz and 5.0, 8.0 and 5.2\% at 20 MHz in aluminum, iron and lithium. The octant velocities are higher by 0.006, 0.17 and 0.49 percentage points on average (Supplement~S10). They lie closer to POGO than the triangular values do, although the refined maps place the triangular velocity nearer the limit. This difference measures sensitivity to the interface treatment. Both couplings share the same interior differences, so their agreement cannot bound the total error.

Resolution matters most at 20 MHz. Direct refinement in lithium gives an attenuation error of about 4\% at 20 cells per longitudinal wavelength, the production resolution, and 22\% at 10 cells. Aluminum and iron have only 10 cells per wavelength at this frequency, and we did not refine them directly. The fourth-order scheme lowered their attenuation by up to 14 and 9\%. Together these tests suggest errors of roughly 10--20\% in the second-order results for these two metals.

Across 10--20 MHz, pure-stress attenuation exceeds the staggered result by 7--17\% in aluminum, 6--21\% in iron and 12--29\% in lithium, and POGO differs by up to about 5, 9 and 7\%. In aluminum and iron this spread is comparable to some departures from the theory. The 95\% intervals between maps have relative half-widths of 0.7--7.4\% at the band centers. Widening the section from 300 to 399 cells increased 5 MHz attenuation by 1.5, 1.4 and 5.0\%, so convergence with width is not established. Supplement~S8 collects these entries, which are neither independent nor bounds to be added in quadrature.

The triangular factor also depends on the order of the stress components, whereas the octant coupling does not. Exchanging the $x$ and $y$ axes on all 15 maps in lithium, the most sensitive metal, changed the attenuation estimated from all maps by at most 0.44\% (band medians 0.05--0.26\%) and the velocity by at most 0.03\%. Supplement~S4 gives the larger changes on a single map.

Finally, the lateral symmetry planes mirror the grain orientations. This can make even a single rotated crystal, which has no grain boundaries, appear to attenuate the wave (Supplement~S8). On an iron grain map the attenuation changes only from 107 to 110 Np/m between widths of 100 and 399 cells, and we use such changes with width as an estimate of boundary sensitivity.

\FloatBarrier
\section{Computational cost}
\label{sec:cost}
All staggered runs use a single GPU. For 190,881,999 cells in single precision the triangular solver in energy coordinates needed 586--891 s and 14.0 GiB on one RTX A6000 (Table~\ref{tab:runtime}). On the same workstation the finite elements took 4.0--4.3 times as long on two cards with 4.6 times the memory, and pure stress 5.7--6.2 times as long. These ratios compare complete implementations at equal grid spacing, not at equal accuracy, with different setup and output. The staggered times are extrapolated from pairs of shorter runs, and repeated estimates on the H100 differ by up to 7\% (Supplement~S9).
\begin{table}[!htbp]
\caption{Time per simulation case and peak GPU memory of second-order solvers. EW and velocity--stress name the variables that are advanced, energy-weighted or physical. Both couplings conserve energy. The octant solver uses the physical variables, because its cell-by-cell energy form would need 15 stress values per cell instead of six.}
\label{tab:runtime}
\centering
\small
\resizebox{0.8\textwidth}{!}{%
\begin{tabular}{lcrrrcc}
\toprule
& & \multicolumn{3}{c}{wall time (s)} & \multicolumn{2}{c}{peak memory (GiB)} \\
\cmidrule(lr){3-5}\cmidrule(lr){6-7}
Solver & GPUs & Al & Fe & Li & per card & all GPUs \\
\midrule
\multicolumn{7}{l}{RTX A6000} \\
Triangular, EW & 1 & 586 & 614 & 891 & 14.0 & 14.0 \\
Pure stress & 2 & 3496 & 3787 & 5071 & 26.1--29.7 & 52.1--59.3 \\
POGO & 2 & 2543 & 2648 & 3563 & 32.5 & 64.9 \\
\midrule
\multicolumn{7}{l}{H100 NVL} \\
Octant, velocity--stress & 1 & 153 & 156 & 239 & 7.7 & 7.7 \\
Triangular, EW & 1 & 171 & 171 & 256 & 13.9 & 13.9 \\
Triangular, velocity--stress & 1 & 214 & 225 & 332 & 18.1 & 18.1 \\
\midrule
\multicolumn{7}{l}{\textit{RTX A6000, scaled from the H100 and not measured}} \\
\textit{Octant, velocity--stress} & 1 & \textit{470} & \textit{460} & \textit{700} & \textit{7.7} & \textit{7.7} \\
\bottomrule
\end{tabular}
}
\par\smallskip
\begin{minipage}{\textwidth}
\footnotesize
Staggered times include energy and boundary-work records. The last row scales the H100 time by the ratio of the two cards for the EW solver. POGO memory is taken from its solver logs.
\end{minipage}
\end{table}

On the H100 the octant solver is 7--11\% faster than the triangular solver in energy coordinates and needs 55\% of its memory, because it has no return pass and stores no intermediate fields. Each cell stores only the index of its grain, so the 21 constants add almost no memory. Combining the operations of each time step into a few GPU kernels made the triangular solver about 30--80 times faster than a version that applies them one at a time (Supplement~S9).

\section{Conclusions}
\label{sec:discussion}
Linking neighboring grid points through different stiffnesses can create energy at grain boundaries. We constructed two couplings that prevent this on the standard staggered grid, for polycrystals with up to 21 independent elastic constants. Both store positive elastic energy for any grain arrangement and stiffness contrast. In our tests, the energy grew by ten to twenty orders of magnitude within 20,000 steps with the conventional coupling, while both new couplings conserved their modified energy to rounding error.

The two couplings have different strengths. In polycrystals, the triangular coupling gives more accurate phase velocities. In lithium it also gives more accurate static stiffness, and more accurate attenuation on fine grids. The octant coupling, which we bring from static homogenization to elastodynamics, is more accurate for scattering at a single grain boundary and for attenuation on coarse grids, and it needs about half the memory. At equal grid spacing, the triangular solver is an estimated four times faster than finite elements on 191 million cells, using one graphics card instead of two.

Attenuation proved much harder to compute than velocity. On the refined iron map at 20 cells per wavelength, the velocity error is 0.08\% after correction for dispersion, but the attenuation error is 3.7\%. Two methods can also agree at the same grid spacing while both overestimate attenuation, so agreement between solvers cannot replace a refinement study. Comparison with theory also depends strongly on the grain correlation. Near $2k_{0L}a=3.7$, the simulated attenuation was 56--81\% above theory for the exponential supplied by the grain-map generator, but within 11\% of the displacement relation for the correlation measured on the maps.

The simulations use uniform density within each metal, voxelized grain boundaries and longitudinal loading, and two questions remain open. The aluminum and iron attenuation at 15 and 20 MHz needs direct refinement. In lithium, lower frequencies and wider sections would show whether the velocity rises toward the static estimate at long wavelengths.

The triangular coupling also gives polycrystals the form that quantum algorithms for wave propagation require, in which a state evolves with a constant squared norm \citep{SchadeWave,Xu2026,Nakanishi2026}. The conventional coupling cannot provide this on the grain maps where its modes grow. The triangular coupling supplies the sparse Hermitian matrix $\mathrm i\Kmat$ for waves without external loading, with all 21 constants, any grain arrangement and nine components per cell. This is a step toward simulating waves in fully anisotropic polycrystals on a quantum computer. The circuit, state preparation, access to the grain map and measurement remain to be developed.
\Needspace{11\baselineskip}
\section*{CRediT authorship contribution statement}

{\noindent 
\textbf{Nathan A. Leo:} Conceptualization, Methodology, Software, Formal analysis, Writing -- original draft.\\[2pt]
\textbf{Ricardo A. Lebensohn:} Conceptualization, Writing -- review \& editing, Supervision.\\[2pt]
\textbf{Christopher M. Kube:} Conceptualization, Methodology, Writing -- review \& editing, Supervision, Funding acquisition.\par}

\section*{Declaration of competing interest}

The authors declare that they have no known competing financial interests or personal relationships that could have appeared to influence the work reported in this paper.

\section*{Data availability}

The grain maps, material data, solver code and receiver traces are available from the corresponding author on reasonable request.

\section*{Use of generative AI}

During the preparation of this work the authors used Claude Opus 5.5 and Claude Opus 5.6 (Anthropic) and GPT Sol 5.6, GPT Sol 6.2, GPT Astra 6 and GPT Astra 6.3 (OpenAI) to create and format figures, queue simulation jobs on a shared H100 cluster, organize and format the \LaTeX\ files, search the literature, review the manuscript for omissions, and check the simulation and analysis code for errors. After using these tools, the authors reviewed and edited the content as needed and take full responsibility for the content of the published article.

\section*{Acknowledgments}

This material stemmed from work supported by the National Science Foundation, United States under Grant Number 2225215. Any opinions, findings, and conclusions or recommendations expressed in this material are those of the authors and do not necessarily reflect the views of the National Science Foundation, United States. The work was inspired during a three-month visit of C.M.K. and N.A.L. to Los Alamos National Laboratory with support from the Distinguished Faculty Scholar program of the Institute for Materials Science. This support is gratefully acknowledged.

\renewcommand{\bibfont}{\footnotesize}
\setlength{\bibsep}{1pt}
\bibliographystyle{elsarticle-harv}
\bibliography{references}

\end{document}


\maketitle

\begin{abstract}
Staggered-grid operators, energy and stability derivations, verification tests, comparison of two stable couplings, grain-correlation coefficients, paired uncertainty estimates and computational benchmarks for elastic waves in anisotropic polycrystals.
\end{abstract}

\renewcommand{\thesection}{S\arabic{section}}
\renewcommand{\thefigure}{S\arabic{figure}}
\renewcommand{\thetable}{S\arabic{table}}
\renewcommand{\theequation}{S\arabic{equation}}
\setcounter{tocdepth}{1}
\begingroup
\makeatletter
\renewcommand*{\l@section}[2]{%
  \addvspace{0.42em}%
  \begingroup\bfseries\@dottedtocline{1}{0pt}{2.5em}{#1}{#2}\endgroup}
\renewcommand{\numberline}[1]{\hb@xt@2.5em{#1\hfil}}
\makeatother
\small\tableofcontents
\endgroup
\clearpage
\FloatBarrier
\section{Detailed construction of the material factor}
\label{app:material-factor}
This section writes out both sides of the triangular coupling: the volume of each sample, the averages that carry strain rates to other grid points, and the transpose that returns the result. It ends with limits on the stored energy.

\subsection{Sample volumes}
For the second-order scheme, let $\Delta V_i(\bm x)$ be the volume represented by stress component $i$ at position $\bm x$. Write $\Delta V_{v_i}(\bm x)$ for the corresponding velocity volume. In the diagonal matrices $\bm W_v$ and $\bm W_\sigma$, the index $k$ denotes the sample identified by $(i,\bm x)$ on the respective grid. Each outer face through a sample halves its volume. On the full velocity grid, $(\bm W_v)_{kk}=\Delta V_{v_i}(\bm x)$ with
\begin{equation}
\Delta V_{v_i}(\bm x)=\left\{
\begin{array}{ccc}
\text{component} & \text{interior} & \text{boundary} \\ \hline
v_x & h^3 & h^3/2\quad (x=x_{\min}\text{ or }x_{\max}) \\
v_y & h^3 & h^3/2\quad (y=y_{\min}\text{ or }y_{\max}) \\
v_z & h^3 & h^3/2\quad (z=z_{\min}\text{ or }z_{\max})
\end{array}\right.
\label{eq:velocity-volume-weights}
\end{equation}
The symmetry conditions set $v_x=0$ on both outer $x$ faces and $v_y=0$ on both outer $y$ faces. We advance $v_z$ on both the loaded and free $z$ faces, using the half-volume in each update.

Normal stresses lie at cell centers and shear stresses on edges. On the full stress grid, $(\bm W_\sigma)_{kk}=\Delta V_i(\bm x)$ with
\begin{equation}
\Delta V_i(\bm x)=\left\{
\begin{array}{cccc}
\text{component} & \text{interior} & \text{one outer face} & \text{two outer faces} \\ \hline
\sigma_{h,1}\ (xx) & h^3 & \text{---} & \text{---} \\
\sigma_{h,2}\ (yy) & h^3 & \text{---} & \text{---} \\
\sigma_{h,3}\ (zz) & h^3 & \text{---} & \text{---} \\
\sigma_{h,4}\ (yz) & h^3 & h^3/2 & h^3/4 \\
\sigma_{h,5}\ (xz) & h^3 & h^3/2 & h^3/4 \\
\sigma_{h,6}\ (xy) & h^3 & h^3/2 & h^3/4
\end{array}\right.
\label{eq:stress-volume-weights}
\end{equation}

Eliminating the boundary shear samples leaves volume $h^3$ for every retained stress. The component order is $xx,yy,zz,yz,xz,xy$ throughout.

\subsection{Discrete material factor}

The factor first averages strain rates and then multiplies them by the grain coefficients. Let $\bm d=\widehat{\bm G}_h\vvec_h$ be the six Kelvin strain rates in Eq.~(6) of the main text. The interpolation $P_{ij}$ in Eq.~(7) transfers $d_j$ to the grid of component $i$. With the grain factor $\bm R_K$ of Section~3.2 of the main text, writing out the blocks of Eq.~(9) gives
\begingroup
\footnotesize
\setlength{\arraycolsep}{2.4pt}
\begin{equation}
\bm T_h=\bm W_\sigma^{1/2}
\begin{bmatrix}
(R_K)_{11}&0&0&0&0&0\\
(R_K)_{21}&(R_K)_{22}&0&0&0&0\\
(R_K)_{31}&(R_K)_{32}&(R_K)_{33}&0&0&0\\
(R_K)_{41}P_{41}&(R_K)_{42}P_{42}&(R_K)_{43}P_{43}&(R_K)_{44}&0&0\\
(R_K)_{51}P_{51}&(R_K)_{52}P_{52}&(R_K)_{53}P_{53}&(R_K)_{54}P_{54}&(R_K)_{55}&0\\
(R_K)_{61}P_{61}&(R_K)_{62}P_{62}&(R_K)_{63}P_{63}&(R_K)_{64}P_{64}&(R_K)_{65}P_{65}&(R_K)_{66}
\end{bmatrix}.
\label{eq:material-factor-action}
\end{equation}
\endgroup
We omit $P_{ij}$ where the grids coincide and the transfer is the identity. Elsewhere $P_{ij}$ averages four neighboring strain rates before multiplication by $(R_K)_{ij}$ at the receiving point.

\subsection{Staggered averages}
\label{sec:averages}

Of the 21 independent stiffness entries, six diagonal and three off-diagonal normal--normal entries act on components that share grid points. The nine normal--shear and three shear--shear couplings require interpolation. We illustrate both cases with the unpaired coupling, Eq.~(8) of the main text. The first is the pair $N$ and $S$ of Fig.~1(c).

\begin{subequations}
\label{eq:unpaired-examples}
\textit{Normal--shear coupling.} The $xx$ strain rate $d_1=D_{x,h}v_x$ lies at cell centers and the $xy$ rate $d_6=(D_{y,h}v_x+D_{x,h}v_y)/\sqrt{2}$ on edges parallel to $z$. Let $S$ be an interior $z$ edge in grain A. Of its four neighboring cell centers $N_1,\ldots,N_4$, choose $N=N_1$ in grain B. Label the four $z$ edges of that cell $S_1,\ldots,S_4$, with $S_1=S$. Applying $P_{61}$ and $P_{16}$ gives
\begin{equation}
\begin{aligned}
 \left.\dot{\sigma}_{h,6}(S)\right|_1
 &=\frac{(C_K)_{61}(S)}4\big[d_1(N_1)+d_1(N_2)+d_1(N_3)+d_1(N_4)\big],\\[4pt]
 \left.\dot{\sigma}_{h,1}(N)\right|_6
 &=\frac{(C_K)_{16}(N)}4\big[d_6(S_1)+d_6(S_2)+d_6(S_3)+d_6(S_4)\big].
\end{aligned}
\label{eq:unpaired-normal-shear}
\end{equation}
The subscript after the bar identifies the contributing strain rate. The first terms connect the same center and edge with weight $1/4$, but the edge uses the stiffness of grain A and the center uses that of grain B.

\textit{Shear--shear coupling.} The $yz$ rate $d_4=(D_{z,h}v_y+D_{y,h}v_z)/\sqrt{2}$ lies on edges parallel to $x$. Two such edges meet each end of $S$. Label these four edges $X_1,\ldots,X_4$ and choose an interior edge $X=X_1$. In turn, four $z$ edges $Z_1,\ldots,Z_4$ meet the ends of $X$, with $Z_1=S$. Applying $P_{64}$ and $P_{46}$ gives
\begin{equation}
\begin{aligned}
 \left.\dot{\sigma}_{h,6}(S)\right|_4
 &=\frac{(C_K)_{64}(S)}4\big[d_4(X_1)+d_4(X_2)+d_4(X_3)+d_4(X_4)\big],\\[4pt]
 \left.\dot{\sigma}_{h,4}(X)\right|_6
 &=\frac{(C_K)_{46}(X)}4\big[d_6(Z_1)+d_6(Z_2)+d_6(Z_3)+d_6(Z_4)\big].
\end{aligned}
\label{eq:unpaired-shear-shear}
\end{equation}
\end{subequations}
The four sampling points are offset by $\pm h/2$ in $x$ and $z$, with $y$ unchanged. Again the two directions have the same interpolation weight, but their stiffness coefficients can differ if the edges belong to different grains.

The triangular factor in Eq.~\eqref{eq:material-factor-action} uses one direction of each of the twelve couplings. Its transpose supplies the reverse direction. For each row below, choose the two signs independently to obtain the four sampling points around $(x,y,z)$. Multiply the average strain rate by the indicated factor coefficient at the target.
\begingroup
\small
\renewcommand{\arraystretch}{1.3}
\begin{equation}
\begin{array}{ccl}
\text{coefficient}&\text{strain rate }d_j&\text{four locations}\\ \hline
(R_K)_{41}&D_{x,h}v_x&(x,y\pm h/2,z\pm h/2)\\
(R_K)_{42}&D_{y,h}v_y&(x,y\pm h/2,z\pm h/2)\\
(R_K)_{43}&D_{z,h}v_z&(x,y\pm h/2,z\pm h/2)\\
(R_K)_{51}&D_{x,h}v_x&(x\pm h/2,y,z\pm h/2)\\
(R_K)_{52}&D_{y,h}v_y&(x\pm h/2,y,z\pm h/2)\\
(R_K)_{53}&D_{z,h}v_z&(x\pm h/2,y,z\pm h/2)\\
(R_K)_{54}&(D_{z,h}v_y+D_{y,h}v_z)/\sqrt2&(x\pm h/2,y\pm h/2,z)\\
(R_K)_{61}&D_{x,h}v_x&(x\pm h/2,y\pm h/2,z)\\
(R_K)_{62}&D_{y,h}v_y&(x\pm h/2,y\pm h/2,z)\\
(R_K)_{63}&D_{z,h}v_z&(x\pm h/2,y\pm h/2,z)\\
(R_K)_{64}&(D_{z,h}v_y+D_{y,h}v_z)/\sqrt2&(x\pm h/2,y,z\pm h/2)\\
(R_K)_{65}&(D_{z,h}v_x+D_{x,h}v_z)/\sqrt2&(x,y\pm h/2,z\pm h/2)
\end{array}
\label{eq:all-staggered-averages}
\end{equation}
\endgroup
Equation~\eqref{eq:all-staggered-averages} applies to retained targets. Along each offset axis, a cell-to-vertex average gives zero at either outer vertex and uses weights $(1/2,1/2)$ elsewhere. The reverse average is its transpose. Thus a stencil that touches an eliminated shear sample receives zero from that sample and retains weight $1/4$ on each remaining term. For example, if two of the four $xy$ edges of a cell lie on a boundary, only the two interior rates contribute to $P_{16}d_6$, each with weight $1/4$. This projection acts on the discrete strain-rate array. It does not impose a physical zero shear strain rate on a traction-free surface.

\subsection{Transpose return}

The triangular stress update in Eq.~(10) of the main text uses $\bm C_h=\bm T_h^*\bm T_h$ with $\bm T_h^*=\bm W_\sigma^{-1}\bm T_h^\trans$. The transpose sends each row contribution back along the same connections, using the same grain coefficient, interpolation weight and square root of the sample volume. The inverse volume matrix then divides each contribution by the volume of the receiving sample.

Let $\bm y$ be one of the four points on grid $j$ used by $P_{ij}$ at an interior target $\bm x$. The contribution of row $i$ at $\bm x$ to the stress rate at $\bm y$ is
\begin{equation}
\left.\dot\sigma_{h,j}(\bm y)\right|_{i,\bm x}
=\frac{\sqrt{\Delta V_i(\bm x)}(R_K)_{ij}(\bm x)}{4\Delta V_j(\bm y)}
(\bm T_h\bm d)_i(\bm x).
\label{eq:four-point-transpose-return}
\end{equation}
For the pair in Eq.~\eqref{eq:unpaired-normal-shear}, set $i=6$, $j=1$, $\bm x=S$ and $\bm y=N$. Both the forward transfer and its transpose use $(R_K)_{61}(S)$ from grain A. For interior samples, both volumes equal $h^3$, so the multiplier of $(\bm T_h\bm d)_6(S)$ is $(R_K)_{61}(S)/(4h^{3/2})$. For the two edges in Eq.~\eqref{eq:unpaired-shear-shear}, the same construction uses $(R_K)_{64}(S)$ in both directions. Each sample receives the sum over all connected rows and targets. Where $P_{ij}$ is the identity, there is a single return per row with weight one. At boundaries we use the actual sample volumes and the constrained rows.

\subsection{Second-order end-face update}
At each end face the normal velocity uses a half cell. The normal stress contributions to $\rho\dot v_z$ at $z_{\min}$ and $z_{\max}$ are, respectively,
\begin{equation}
 \frac{2}{h}\big[\sigma_{h,3}(z_{\min}+h/2)-p(t)\big],
 \qquad -\frac{2}{h}\sigma_{h,3}(z_{\max}-h/2).
\label{eq:end-face-terms}
\end{equation}
The transverse differences of boundary shear stress vanish there. On the lateral faces we hold the normal velocity at zero and omit its update.

\FloatBarrier
\subsection{Limits on the stiffness of the two couplings}
\label{sec:stiffness-limits}
Every nonzero strain field stores positive energy (Section~3.2 of the main text). Here we show how small or large that energy can be. Let $c_-$ and $c_+$ be the smallest and largest eigenvalues of $\bm C_K$ over all grains, and measure a strain field by $\|\bm{\varepsilon}_h\|_\sigma^2=\bm{\varepsilon}_h^\trans\bm W_\sigma\bm{\varepsilon}_h$. Let $\kappa\ge1$ be the largest factor by which any interpolation $P_{ij}$ can increase this norm. The four-point averages have $\kappa=1$, and the fourth-order interpolation with its boundary rows has $\kappa\le1.02$. For the triangular coupling,
\begin{equation}
 \frac{c_-}{\chi^2}\,\|\bm{\varepsilon}_h\|_\sigma^2
 \le\bm{\varepsilon}_h^\trans\bm W_\sigma\bm C_h\bm{\varepsilon}_h
 \le6\kappa^2c_+\,\|\bm{\varepsilon}_h\|_\sigma^2,
 \qquad \chi=\sum_{m=0}^{5}\Bigl(\kappa\sqrt{5c_+/c_-}\Bigr)^m .
 \label{eq:coupling-bounds}
\end{equation}

\textit{Setup.} Split Eq.~\eqref{eq:material-factor-action} as $\bm T_h=\bm W_\sigma^{1/2}(\bm\Delta+\bm N)$, where $\bm\Delta$ holds the diagonal entries $(R_K)_{ii}$ and $\bm N$ holds the entries below the diagonal. The middle expression in Eq.~\eqref{eq:coupling-bounds}, which is twice the stored energy, is then $\|(\bm\Delta+\bm N)\bm{\varepsilon}_h\|_\sigma^2$. Two facts about each grain are needed. The squared entries in row $i$ of $\bm R_K$ sum to $(\bm R_K\bm R_K^\trans)_{ii}\le c_+$. The diagonal satisfies $(R_K)_{ii}=1/(L_K)_{ii}\ge\sqrt{c_-}$, because $(L_K)_{ii}^2\le(\bm S_K)_{ii}\le1/c_-$.

\textit{Upper limit.} By the Cauchy--Schwarz inequality, row $i$ of $(\bm\Delta+\bm N)\bm{\varepsilon}_h$ has squared norm at most $\kappa^2c_+\sum_{j\le i}\|\varepsilon_{h,j}\|_\sigma^2$. Each strain component appears in at most six rows, which gives the factor of six.

\textit{Lower limit.} The same argument applied to $\bm\Delta^{-1}\bm N$, which has only five nonzero rows, gives $\|\bm\Delta^{-1}\bm N\|_\sigma\le\kappa\sqrt{5c_+/c_-}$. This matrix has zeros on and above the diagonal blocks, so its sixth power vanishes and the inverse is a finite sum,
\begin{equation}
 (\bm\Delta+\bm N)^{-1}=\sum_{m=0}^{5}(-\bm\Delta^{-1}\bm N)^m\bm\Delta^{-1}.
\end{equation}
Its norm is at most $\chi/\sqrt{c_-}$, which gives the lower limit.

Neither limit involves the grid spacing, the number of grains or their arrangement. The lower limit is very conservative at strong contrast. On the crops used for the free-evolution tests, the smallest eigenvalue of $\bm C_h$ was at least 0.71 times $c_-$. For the octant coupling the limits are simpler. The octants that touch a sample make up its volume, so $\sum(h^3/8)\,|\bm{\varepsilon}_o|^2=\|\bm{\varepsilon}_h\|_\sigma^2$ and twice the stored energy lies between $c_-\|\bm{\varepsilon}_h\|_\sigma^2$ and $c_+\|\bm{\varepsilon}_h\|_\sigma^2$.

\section{Energy and stability algebra for explicit time stepping}
\label{app:energy-algebra}

In velocity and stress, the form used with the octant coupling, one time step is
\begin{equation}
\begin{aligned}
 \vvec_h^{n+1/2}&=\vvec_h^{n-1/2}+\Delta t\,\bm M_v^{-1}
 \big(\bm W_v\widehat{\bm D}_h^0\bm\sigma_h^n+\bm b_\Gamma p_n\big),\\
 \bm\sigma_h^{n+1}&=\bm\sigma_h^n+\Delta t\,\bm C_h\widehat{\bm G}_h\vvec_h^{n+1/2}.
\end{aligned}
\label{eq:physical-step}
\end{equation}
Equations~(19) and (20) of the main text are the same step in energy coordinates, and Eq.~(21) defines the invariant $I_h^n$. We now show that the invariant is conserved and positive. Set $p_n=0$. A difference of squared norms is the scalar product of the difference and the sum, so one step changes the kinetic and elastic terms by
\begin{equation}
\begin{aligned}
\tfrac12\left(\norm{\qv^{n+1/2}}_2^2-\norm{\qv^{n-1/2}}_2^2\right)
&=\tfrac{\Delta t}{2}
(\qv^{n+1/2}+\qv^{n-1/2})^{\trans}\Aop\qs^n,\\
\tfrac12\left(\norm{\qs^{n+1}}_2^2-\norm{\qs^n}_2^2\right)
&=-\tfrac{\Delta t}{2}
(\qv^{n+1/2})^{\trans}\Aop(\qs^{n+1}+\qs^n).
\end{aligned}
\label{eq:time-step-energy-changes}
\end{equation}
In the sum of the two lines the terms in $(\qv^{n+1/2})^{\trans}\Aop\qs^n$ cancel. The remainder is the negative of the change in the cross term $\tfrac{\Delta t}{2}(\qv^{n-1/2})^{\trans}\Aop\qs^n$, so $I_h^{n+1}=I_h^n$. With the source active the same calculation leaves the boundary work of Eq.~(22) of the main text.

Completing the square in the velocity gives
\begin{equation}
\begin{aligned}
I_h^n
&=\tfrac12\left\|\qv^{n-1/2}+\tfrac{\Delta t}{2}\Aop\qs^n\right\|_2^2
+\tfrac12\norm{\qs^n}_2^2-\tfrac{\Delta t^2}{8}\norm{\Aop\qs^n}_2^2\\
&\ge\tfrac12\left\|\qv^{n-1/2}+\tfrac{\Delta t}{2}\Aop\qs^n\right\|_2^2
+\tfrac12\left[1-\left(\tfrac{\Delta t}{2}\sigma_{\max}(\Aop)\right)^2\right]\norm{\qs^n}_2^2 ,
\end{aligned}
\label{eq:energy-stability-bound}
\end{equation}
because $\norm{\Aop\qs^n}_2\le\sigma_{\max}(\Aop)\norm{\qs^n}_2$. The invariant is therefore positive when $\tfrac{\Delta t}{2}\sigma_{\max}(\Aop)<1$. The eigenvalues of $\Kmat$ are $\pm\mathrm i$ times the singular values of $\Aop$, together with zeros, so $\omega_{\max}=\sigma_{\max}(\Aop)$ and this is the stability condition, Eq.~(23) of the main text.

\FloatBarrier
\section{Courant number and phase correction}
\label{sec:courant-study}

We give the homogeneous interior stability limits, the critical time step measured on the grain maps, and the phase relations. For the interior limits, $C=c_{\mathrm{ref}}\Delta t/h$ uses the longitudinal speed of a homogeneous isotropic solid on a cubic grid. In such a solid the longitudinal speed is both the fastest and the axial speed, so $C$, $C_{\mathrm{nom}}$, and $C_{\mathrm{ax}}$ coincide.

The second-order difference $D_{a,h}^{(2)}=D_{a,h}$ of Eq.~(5) of the main text uses the nearest pair of samples. The fourth-order difference adds a farther pair to cancel the leading spatial error. For any velocity or stress component $f$, it is
\begin{equation}
\begin{aligned}
D_{a,h}^{(4)}f(\bm x)
&=\frac{9}{8h}\left[f(\bm x+\tfrac h2\bm e_a)-f(\bm x-\tfrac h2\bm e_a)\right]\\
&\quad-\frac{1}{24h}\left[f(\bm x+\tfrac{3h}{2}\bm e_a)-f(\bm x-\tfrac{3h}{2}\bm e_a)\right].
\end{aligned}
\label{eq:fourth-order-stencil}
\end{equation}
Here $a=x,y,z$ and $\bm e_a$ is the unit vector along that axis. Both orders use the same second-order explicit time stepping.

Section~\ref{sec:fourth-closures} gives the boundary rows. The fourth-order interior interpolation uses $(-1,9,9,-1)/16$ along each offset axis. The two-axis transfer is the tensor product of the two one-dimensional interpolations. For example, $P_{64}$ interpolates along $x$ and $z$ and preserves $y$. At a boundary we replace only the affected one-dimensional rows. The transpose reverses the transfer with the same coefficients and masks. We checked the resulting discrete power balance on an $8\times9\times10$ heterogeneous test grid by assembling the fourth-order matrix in energy-weighted variables. Every entry of $\Kmat+\Kmat^{\trans}$ was zero in double precision for the symmetry and traction closures used here.

The weights set the time-step limit. Applied to a plane wave, a difference along axis $a$ responds most strongly to the shortest wave the grid can hold, $k_ah=\pi$, where its magnitude is $(2/h)B$ with $B$ the sum of the absolute weights of the sample pairs, $B=1$ at second order and $B=9/8+1/24=7/6$ at fourth. In a homogeneous isotropic solid the longitudinal wave is the fastest mode. With this largest response along all three axes $\omega_{\max}=2\sqrt3\,c_{\mathrm{ref}}B/h$, and $\omega_{\max}\Delta t<2$ gives $C<1/(\sqrt3\,B)$,
\begin{equation}
\begin{aligned}
C&<\frac1{\sqrt3\times1}=\frac1{\sqrt3}\simeq0.577,
&&\text{second order},\\
C&<\frac1{\sqrt3\times(7/6)}=\frac6{7\sqrt3}\simeq0.495,
&&\text{fourth order}.
\end{aligned}
\label{eq:interior-courant-limits}
\end{equation}
These are homogeneous interior reference limits. Boundary closures and heterogeneous material coupling must satisfy Eq.~(23) of the main text for the full operator. We therefore computed $\omega_{\max}$ directly on corner crops of one grain map for each metal, with the production boundary conditions. An iterative (Lanczos) eigenvalue solve of $\Aop\Aop^{\trans}$ gives the critical time step $2/\omega_{\max}$. As the crop grows from $32^3$ to $128^3$ cells (21 to 662 grains), the critical Courant number in the $c_{\max}$ convention decreases from 0.585 to 0.579 in aluminum, from 0.602 to 0.581 in iron, and from 0.615 to 0.582 in lithium. It changes by less than 0.3\% between the two largest crops. These polycrystal limits lie just above the homogeneous second-order value $1/\sqrt3\simeq0.577$, and the production value $C_{\mathrm{nom}}=0.3$ is about half of them.

Homogeneous calculations behave as predicted. In isotropic aluminum, iron and lithium on a $32^3$ grid, second-order runs with a localized source stay bounded for $C\le0.5$ and grow without bound for $C\ge0.6$. Plane-wave runs in lithium on the production grid give pulse speeds within 0.001 percentage points of the dispersion relations below, for Courant numbers from 0.025 to 1 at second order and up to 0.4 at fourth. The fourth-order runs grow at every $C\ge0.5$.

The same wave calculation gives the phase error. For a homogeneous longitudinal wave traveling along one coordinate axis, with $S$ and $C_{\mathrm{ax}}$ as in Section~\ref{sec:estimator} and numerical wavenumber $k_h$, combining the velocity and stress updates gives the dispersion relation. On the branch that approaches the physical wave as $h$ and $\Delta t$ decrease, the relations for the two spatial orders are
\begin{align}
\sin(k_h\,h/2)&=\frac{\sin(\pi C_{\mathrm{ax}}/S)}{C_{\mathrm{ax}}}
&&\text{second order},\label{eq:second-order-dispersion-sine}\\
\frac98\sin(k_h\,h/2)-\frac1{24}\sin(3k_h\,h/2)
&=\frac{\sin(\pi C_{\mathrm{ax}}/S)}{C_{\mathrm{ax}}}
&&\text{fourth order}.\label{eq:fourth-order-dispersion}
\end{align}
The left sides contain the spatial weights, and the right side contains the time-step effect. For the receiver correction, the Fourier frequency $f$ and Courant number are fixed, and we solve for $k_h$ on the branch connected to the long-wave solution. Taking the inverse sine of the second-order relation gives Eq.~(25) of the main text. The phase speed is $2\pi f/k_h$, so the signed relative phase-speed error is
\begin{equation}
\frac{2\pi f/k_h}{V_{0L}}-1
=\frac{2\pi}{S k_h\,h}-1
=\frac{1}{1+\epsilon_{\mathrm{FD}}(f)}-1.
\label{eq:general-phase-speed-error}
\end{equation}
A positive value means the numerical wave travels too fast. The limit $C_{\mathrm{ax}}\to0$ replaces the right side by $\pi/S$ and leaves only spatial dispersion. These relations describe a homogeneous axial wave. They do not include grain scattering, boundary reflections, or the effect of a finite pulse bandwidth on a measured arrival time. Expanding the relations for small $fh/V_{0L}$ gives the leading phase-speed errors,
\begin{equation}
\begin{aligned}
\frac{V_h^{(2)}}{V_{0L}}-1&\simeq-\frac1{24}\left(\frac{2\pi fh}{V_{0L}}\right)^2+\frac{(2\pi f\Delta t)^2}{24},\\
\frac{V_h^{(4)}}{V_{0L}}-1&\simeq-\frac3{640}\left(\frac{2\pi fh}{V_{0L}}\right)^4+\frac{(2\pi f\Delta t)^2}{24},
\end{aligned}
\label{eq:phase-error-competing-terms}
\end{equation}
where the superscript is the spatial order. The first term is spatial and negative, the second comes from the time step and is positive. At fourth order they cancel at one Courant number for a given frequency, which Section~\ref{sec:fourth-order} uses.

\FloatBarrier
\subsection{Fourth-order boundary stencils}
\label{sec:fourth-closures}
Near a boundary the wide interior stencil would reach outside the grid. This subsection gives the one-sided rows (closures) that replace it there and keep the power balance exact.

Index vertices $jh$ by $j=0,\ldots,n$ and cell centers $(k+1/2)h$ by $k=0,\ldots,n-1$. The derivative $D_+/h$ and interpolation $P_+$ use weights $\bm b_D$ and $\bm b_P$ on vertices $k-1$ to $k+2$ in the interior,
\begin{equation}
 \bm b_D=(1,-27,27,-1)/24,\quad
 \bm b_P=(-1,9,9,-1)/16 .
 \label{eq:interior-rows}
\end{equation}
Center-to-vertex rows use centers $j-2$ to $j+1$ in the same order.

\textit{Lateral symmetry planes.} Extend normal velocity and vertex-based shear components by odd reflection and set their face values to zero. Reflect tangential velocities and cell-based strains evenly. Both endpoints have weight $1/2$ and all other points have unit weight.

\textit{Traction faces.} Along $z$, Table~\ref{tab:traction-coefficients} replaces the first four rows of $D_+$ and five of $P_+$. At the upper face map $(k,j)$ to $(n-1-k,n-j)$ and reverse only the derivative sign. Use the interior stencil elsewhere. Reflect the four tabulated weights at the upper face and use unit weights in between. Each volume is $h^3$ times the three axis weights.

Let $H_{\rm v}$ and $H_{\rm c}$ contain the vertex and center weights on their diagonals. Let $Q$ zero the two endpoint entries of a vertex array. Both endpoint velocities enter the normal strain rate through $D_+/h$. The tangential derivative $D_-/h$ and the two strain interpolations use
\begin{equation}
 D_-=-QH_{\rm v}^{-1}D_+^\trans H_{\rm c},\qquad
 P_+Q,\qquad P_-=QH_{\rm v}^{-1}P_+^\trans H_{\rm c}.
\label{eq:closure-rows}
\end{equation}
Projection removes the endpoint terms in the summation-by-parts identity. The normal velocity uses $-H_{\rm v}^{-1}D_+^\trans H_{\rm c}/h$ without projection. At the lower face, the load adds $-p(t)/(h\,w_{\rm v}(0))$ to $\rho\dot v_z$. The upper face is unloaded. Before projection the boundary derivative and interpolation reproduce polynomials through degrees two and one, respectively. In energy coordinates scale each entry by the square root of the output-to-input weight ratio and transpose for the return, negating the divergence block.

\begin{table}[!htbp]
\caption{Fourth-order scheme at the lower traction face. The first block gives dimensionless quadrature weights. The remaining blocks give the dimensionless vertex-to-cell derivative $D_+$ and interpolation $P_+$ before masking. Row $k$ is a cell and column $j$ a vertex. Entries outside the listed columns of these rows vanish. Coefficients are rounded to 13 decimal places.}
\label{tab:traction-coefficients}
\centering
\footnotesize
\setlength{\tabcolsep}{3pt}
\renewcommand{\arraystretch}{1.06}
\begin{tabular}{crrrr}
\toprule
& $0$ & $1$ & $2$ & $3$ \\
$w_{\rm v}$ & $0.3467140921408$ & $1.2515243902442$ & $0.8734756097558$ & $1.0282859078592$ \\
$w_{\rm c}$ & $1.1255081300814$ & $0.7484756097558$ & $1.1681910569109$ & $0.9578252032519$ \\
\midrule
\multicolumn{5}{l}{$D_+$} \\[2pt]
$k$ & $j=0$ & $j=1$ & $j=2$ & $j=3$ \\
$0$ & $-0.9855198161319$ & $0.9644954217721$ & $0.0362942486182$ & $-0.0406571151677$ \\
$1$ & $-0.0096543257320$ & $-1.0068377988293$ & $1.0032754364780$ & $0.1277437408617$ \\
$2$ & $0.1616155524736$ & $-0.4262409405504$ & $-0.6428119695220$ & $0.8697260271323$ \\
$3$ & $-0.0755474485949$ & $0.1732852205704$ & $-0.0426481489068$ & $-1.1562923907537$ \\
\midrule
\multicolumn{5}{l}{$D_+$} \\[2pt]
$k$ & $j=4$ & $j=5$ &  &  \\
$0$ & $0.0420488780521$ & $-0.0166616171428$ &  &  \\
$1$ & $-0.1896909671802$ & $0.0751639144018$ &  &  \\
$2$ & $0.0858698541350$ & $-0.0481585236685$ &  &  \\
$3$ & $1.1251255889203$ & $-0.0239228212354$ &  &  \\
\midrule
\multicolumn{5}{l}{$P_+$} \\[2pt]
$k$ & $j=0$ & $j=1$ & $j=2$ & $j=3$ \\
$0$ & $0.4284402810969$ & $0.6529476470553$ & $-0.0632314115622$ & $-0.0268841184831$ \\
$1$ & $-0.1113220693302$ & $0.6222829117885$ & $0.5640439452067$ & $-0.0710468523365$ \\
$2$ & $-0.0456905026928$ & $0.0047511585079$ & $0.5495442622378$ & $0.5521405102546$ \\
$3$ & $-0.0124476046517$ & $0.0337770997770$ & $-0.0857211698659$ & $0.5564494769677$ \\
$4$ & $0.0131207923201$ & $0.0129601047863$ & $-0.0373968538451$ & $-0.0662659017079$ \\
\midrule
\multicolumn{5}{l}{$P_+$} \\[2pt]
$k$ & $j=4$ & $j=5$ & $j=6$ & $j=7$ \\
$0$ & $0.0010297188778$ & $0.0006339024464$ & $0.0025687202069$ & $0.0044952603620$ \\
$1$ & $0.0047209708974$ & $-0.0009058187715$ & $-0.0028265772561$ & $-0.0049465101982$ \\
$2$ & $-0.0534657466960$ & $-0.0011686811688$ & $-0.0022221819791$ & $-0.0038888184635$ \\
$3$ & $0.5712733281995$ & $-0.0632572766630$ & $-0.0000268559141$ & $-0.0000469978496$ \\
$4$ & $0.5730857269066$ & $0.5619191776669$ & $-0.0606538349552$ & $0.0032307888283$ \\
\bottomrule
\end{tabular}
\end{table}
\FloatBarrier
\section{Dispersion, interface and symmetry tests}
\label{sec:interface-tests}
\subsection{Single crystals}
An isotropic solid cannot test the normal--shear terms of $\bm T_h$ because they vanish. We therefore rotated lithium and iron crystals so that all 21 stiffness entries were nonzero. Both crystals were tested at intrinsic $ZXZ$ Euler angles $(37^\circ,53^\circ,71^\circ)$ and lithium also at $(113^\circ,29^\circ,211^\circ)$.

For each wave vector $\bm k$, we sampled the real and imaginary parts of a single plane wave, $\cos(\bm k\cdot\bm x)$ and $\sin(\bm k\cdot\bm x)$, at the staggered velocity faces of a $16^3$ grid. We set one velocity component at a time to each pattern and the other two to zero. We applied the stress-rate operator followed by the velocity-rate operator, without time stepping. For each of the three output components we combined the cosine and sine responses and removed the spatial phase at that component's location. The negative of this response gives one column of a $3\times3$ matrix whose eigenvalues are the squared angular frequencies $\omega^2$.

\begin{figure}[!htbp]
\centering
\includegraphics[width=0.72\textwidth]{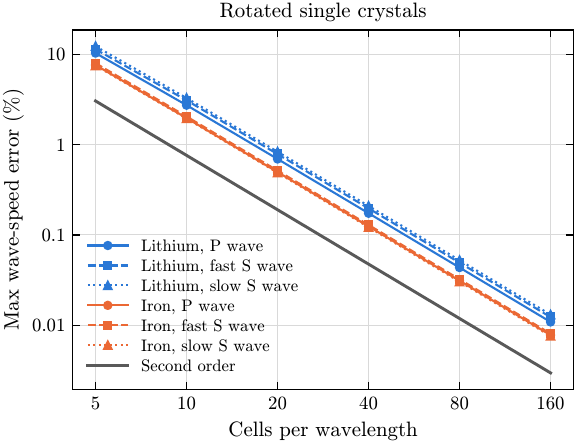}
\caption{Maximum relative phase-velocity error over 200 directions for the first orientation of each crystal. P denotes the quasi-longitudinal mode and S the two quasi-shear modes. All three have the same wavelength $2\pi/|\bm k|$. The black line shows second-order convergence.}
\label{fig:rotated-dispersion}
\end{figure}

We averaged each matrix entry over the central $6^3$ samples. The largest deviation from an entry's mean, divided by the largest absolute entry of the mean matrix, was below $10^{-12}$. This checks that the interior response has the expected spatial dependence. To measure dispersion, we compared each phase velocity $\omega/|\bm k|$ with the exact value for the same crystal and direction, given by the Christoffel equation. For each mode and orientation we took the maximum absolute relative error over 200 directions. These maxima range from 2.0--3.3\% at 10 cells per wavelength, 0.49--0.85\% at 20, and 0.008--0.013\% at 160. All three modes converge at second order (Fig.~\ref{fig:rotated-dispersion}). The rotated lithium crystal has about 1.8 times the error of the same crystal aligned with the grid.

In a homogeneous rotated crystal the unpaired coupling also gives second-order wave speeds. The largest triangular error was up to about 20\% larger than the unpaired error in aluminum and iron, and smaller in lithium (3.3 versus 6.4\% at 10 cells per wavelength). A test without grain boundaries therefore does not reveal the instability of the unpaired coupling.
\subsection{Mode conversion}
A lithium bicrystal tests reflection and transmission at a grain boundary. One grain has its cube axes along the grid, and the other has $[110]$ along $z$. Their longitudinal stiffnesses along $z$ are 13.4 and 21.95 GPa. Both orientations are mirror-symmetric about the lateral faces, so a uniform traction produces a one-dimensional wave arriving normally at the interface without conversion to shear. For a wave incident from the softer grain, the longitudinal impedance of grain $i$ is $Z_i=\sqrt{\rho_i C_i}$, where $C_i$ is its axial stiffness. Continuity of traction and velocity gives the reflected and transmitted stress amplitudes relative to the incident amplitude,
\begin{equation*}
 R=(Z_2-Z_1)/(Z_2+Z_1)=0.1228,\qquad T=1+R=1.1228 .
\end{equation*}

We isolated the incident, reflected and transmitted pulses in time and divided each outgoing Fourier magnitude by the incident magnitude. For a 5 MHz source we calculated the median absolute relative error in each ratio over 3--7 MHz. The errors in reflection and transmission, respectively, fell from 6.4 and 7.8\% at 8 cells per wavelength to 2.6 and 0.83\% at 16, 0.75 and 0.11\% at 32, and 0.19 and 0.027\% at 64. The normal--shear couplings vanish for these orientations.

The second lithium bicrystal tests the averaged couplings at an interface. Two generically rotated grains meet at a cell face normal to $z$, so a longitudinal wave converts into both quasi-shear modes on reflection and transmission. The lateral symmetry conditions would constrain the converted motion. We therefore use the same spatial operator with fields uniform in $x$ and $y$, verified against its three-dimensional form to rounding error. Against the exact normal-incidence solution, the magnitudes of the six reflection and transmission coefficients and the energy partition converge at second order. Their phase converges only at first order. The largest error, per unit incident amplitude, falls from $9.4\times10^{-2}$ at 8 cells per shortest wavelength to $1.0\times10^{-2}$ at 64. The weak converted slow-shear reflection, which carries 0.04\% of the incident energy, has the largest relative error, 27\% at 64 cells per wavelength, while the transmitted longitudinal coefficient is within 0.2\%. The mirror-symmetric bicrystal above and a homogeneous control converge at second order, so the first-order error comes from the treatment of the interface for the shear samples. The test does not distinguish the effect of assigning each shear sample to one grain from the effect of averaging the coupled components.

The triangular coupling assigns each interface edge to the grain on its lower side. Averaging the compliances of the adjoining grains instead lowers the largest complex coefficient error in this bicrystal by a factor of 4--5 without changing its order. Over 40 random lithium pairs, however, the median error at 16 cells per shortest wavelength fell only from 3.1 to 2.8\%, and in two periodic lithium polycrystals the static stiffness error at four cells per voxel edge rose from 0.8 to 1.9--2.0\%. Averaging also needs a factor for every combination of grains at an edge. We keep one factor per grain.

Positive energy makes the scheme stable, but does not by itself show that it converges to the right solution. For a fixed grain map, stencils inside a grain are second-order accurate. A stencil that crosses a grain boundary combines samples from different grains, and where the strain jumps its local error need not shrink with $h$. Such stencils fill only a layer about one cell thick. If the strain is bounded, their contribution to the work done on a smooth test field is therefore proportional to $h$. With the grid-independent limits of Section~\ref{sec:stiffness-limits}, this is consistent with the first-order interface errors of both couplings. It is not a convergence proof, because the strain can be singular along grain edges and at corners.

\subsection{Component ordering and reflected geometry}
The order $xx,yy,zz,yz,xz,xy$ determines which entries of the triangular factor multiply interpolated strains. Relabeling the axes changes the order in which the physical components enter the factorization. For the rotated lithium crystal this changed the computed phase velocities by up to 2.2\% at 10 cells per wavelength and 0.56\% at 20. The fourfold reduction is consistent with second-order convergence for either ordering.

We exchanged the $x$ and $y$ axes of map 1 and relabeled every grain stiffness, which leaves the physical problem unchanged. Across aluminum, iron, and lithium at 5 and 20 MHz, the median change in single-map attenuation was at most 0.05\% in aluminum and iron, 0.07\% in lithium at 5 MHz, and 0.8\% in lithium at 20 MHz. The largest median relative change in phase velocity was 0.041\%. The medians conceal larger changes at individual frequencies. In lithium at 20 MHz the maximum relative differences reached 27.3\% in attenuation and 1.25\% in phase velocity. These single-map comparisons use windows of $\pm2.5$ periods about each envelope peak and $0.6f_0<f<1.4f_0$. Averaging over the 15 maps reduces the changes (Section~6.4 of the main text).

\FloatBarrier
\section{Refinement and lateral width}
\label{sec:refinement}
\begin{figure}[!htbp]
\centering
\includegraphics[width=\linewidth]{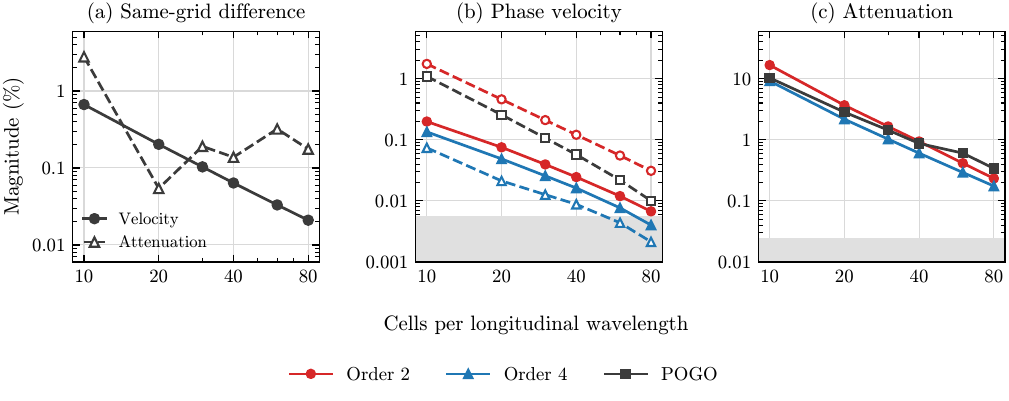}
\caption{Refinement of one fixed iron polycrystal at 5 MHz and $C_{\mathrm{nom}}=0.3$. (a) Absolute difference between finite elements (POGO) and the second-order staggered grid, relative to the latter. (b,c) Absolute relative errors against a second-order $h^2$ extrapolation from 60 and 80 cells per wavelength. In (b), dashed curves are uncorrected and solid curves have homogeneous dispersion removed. Shading marks the spread of the $h^2$ extrapolations of the other methods.}
\label{fig:scaling}
\end{figure}

Figure~\ref{fig:scaling} compares refinement on one fixed iron geometry. The geometry is a crop of one iron map, coarsened to a $40\times40\times120$ base grid with spacing $4h$. Each refinement level repeats every base voxel the same number of times along each axis. The refinement therefore converges to this voxelized map, not to smooth grain boundaries, and the coarsest level has only about five cells across a grain.

The same-grid comparison in panel (a) measures the difference between two discretizations without choosing a reference solution. Panels (b,c) use an $h^2$ extrapolation of the second-order results from the two finest grids. Extrapolations of the other methods differ from it by up to 0.005\% in velocity and 0.02\% in attenuation. After dispersion is removed, the velocity also has a first-order part from the interfaces (Section~\ref{sec:couplings}). The common limit found there with a first-order term differs from the $h^2$ extrapolation of the triangular velocities by about 0.005\%, similar to that spread. Corrected velocity errors of this size, at 80 cells per wavelength, therefore cannot support a ranking or a convergence rate. The physical and energy-weighted forms give overlapping results.

Most of the velocity gain at fourth order comes from homogeneous dispersion (Section~4.4 of the main text). Table~\ref{tab:corrected-refinement} applies the homogeneous correction of each spatial order, Eqs.~\eqref{eq:second-order-dispersion-sine} and~\eqref{eq:fourth-order-dispersion}. The velocity errors then differ by a factor of 1.5--1.7, close to the factor for attenuation, which falls to about 1.3 at the finest spacings. After correction both orders approach the reference from below. At fourth order the correction increases the error, because the homogeneous time-step error of the uncorrected result has the opposite sign and hides part of it. The interior stencil therefore accounts for little of the remaining error in either quantity. One possible explanation is that both remain sensitive to the coupling and to the staircase representation of the stiffness jumps. The coupling comparison in Section~\ref{sec:couplings} supports this explanation, because changing only the material coupling on the same map changes the attenuation error at 10 cells per wavelength from 17 to 1.5\%.
\begin{table}[!htbp]
\centering
\small
\caption{Median phase-velocity and attenuation errors on the fixed iron map at 5 MHz against the $h^2$ extrapolation of Fig.~\ref{fig:scaling} (\%). The corrected velocities remove homogeneous dispersion at the matching spatial order. The reference is uncertain by about 0.005\% in velocity and 0.02\% in attenuation, so the corrected velocities in the last row are not resolved.}
\label{tab:corrected-refinement}
\setlength{\tabcolsep}{4pt}
\begin{tabular}{rrrrrrr}
\toprule
& \multicolumn{2}{c}{Velocity, uncorrected} & \multicolumn{2}{c}{Velocity, corrected} & \multicolumn{2}{c}{Attenuation} \\
\cmidrule(lr){2-3}\cmidrule(lr){4-5}\cmidrule(lr){6-7}
Cells/$\lambda$ & Order 2 & Order 4 & Order 2 & Order 4 & Order 2 & Order 4 \\
\midrule
10 & 1.745 & 0.074 & 0.199 & 0.135 & 16.7 & 9.2 \\
20 & 0.459 & 0.021 & 0.075 & 0.049 & 3.7 & 2.2 \\
30 & 0.210 & 0.013 & 0.040 & 0.026 & 1.7 & 1.0 \\
40 & 0.121 & 0.009 & 0.025 & 0.016 & 0.9 & 0.6 \\
60 & 0.055 & 0.004 & 0.012 & 0.008 & 0.4 & 0.3 \\
80 & 0.031 & 0.002 & 0.007 & 0.004 & 0.2 & 0.2 \\
\bottomrule
\end{tabular}
\end{table}

On this coarsened geometry, the second-order attenuation error at the production spacing is about 1\% (Fig.~\ref{fig:scaling}c). The observed orders from three successive levels, which do not use the extrapolation, are 1.9--2.3 for attenuation and for the uncorrected velocity, whose error is mostly homogeneous dispersion.

The iron study is at 5 MHz, so it does not bound the discretization error of the 15 and 20 MHz points of Section~6.2 of the main text, where shear waves have only 5--7 cells per wavelength in aluminum and iron. We therefore also refined one lithium crop at 20 MHz in the same way, from 10 to 40 cells per longitudinal wavelength. This test uses staggered time stepping on an $80\times80\times240$ base map obtained by subsampling a $160\times160\times480$ crop of realization 1. The receiver windows follow the pulse peaks as in the axis exchange test of Section~\ref{sec:interface-tests}. The level with 20 cells per wavelength has the production spacing. Against an $h^2$ extrapolation of the two finest levels, the coarser grids give higher attenuation. At 10, 20, 30, and 40 cells per wavelength the attenuation errors are 22, 3.9, 1.6, and 0.9\%, and the uncorrected phase-velocity errors are 2.0, 0.60, 0.27, and 0.15\%. The observed orders from three successive levels are 2.3--2.6 for attenuation and 1.6--1.9 for velocity. Since the velocity order is below 2, the velocity errors against the $h^2$ extrapolation may be slightly underestimated. The level with 10 cells per longitudinal wavelength has about the resolution of the aluminum and iron runs at 20 MHz, with 10 longitudinal and 5 shear cells per wavelength (Table~3 of the main text). Its 22\% error, and the differences of up to 14\% in aluminum and 9\% in iron between spatial orders at 20 MHz (Section~\ref{sec:fourth-order}), suggest that the 15 and 20 MHz attenuations in aluminum and iron may be in error by roughly 10--20\%.

The width series used a Chebyshev expansion of the response of the same staggered spatial operator, evaluated at the receiver times. The same algorithm is used at every width. At 5 MHz, increasing the lateral width of nested sections to 399 cells, from 40 cells in aluminum, 100 in iron, and 120 in lithium, increased attenuation by 5.9, 3.1, and 10.4\%. The starting widths differ, so these totals are not comparable between metals. Between 300 and 399 cells the change was $+1.5$\% in aluminum, $+1.4$\% in iron, and $+5.0$\% in lithium. The values are therefore not yet converged with width, and we treat this as a systematic bias of a few percent, larger in lithium, whose usable band at 5 MHz is narrow. These results use one realization per metal and combine lateral-boundary sensitivity with changes in grain sampling. The symmetry planes also mirror the grains adjacent to them, which enlarges those grains and changes the local correlation statistics. On the lithium map, widening the section from 200 to 399 cells lowered the 5 MHz phase velocity by 0.17\%, further from the static value of Section~6.3 of the main text.

\FloatBarrier
\section[Grain maps, receivers and reference methods]{Microstructures, receiver processing and reference methods}
\subsection{Properties of the maps}
\label{sec:materials}
Section~5.1 of the main text describes the 15 maps. The mean grain diameter is 0.30--0.62 mm. The cell size is chosen so that a 5 MHz longitudinal wave spans 40 cells in aluminum and iron and 80 cells in lithium, so the lithium grains are about half the physical size of the others.

For the simulations we average the stiffness over all cells of each map. The largest of the three diagonal moduli $C_{11}$, $C_{22}$, and $C_{33}$ of this average and the material density give a longitudinal speed, and its mean over the 15 maps is the reference speed $V_{0L}$ in Table~2 of the main text. Using $C_{33}$, the modulus along the propagation direction, would lower $V_{0L}$ by at most 0.025\%. For uniformly distributed crystal orientations, the Voigt reference speeds $V_{0L,\mathrm{random}}$ are 6317.5, 5899.9, and 6156.5 m/s for aluminum, iron, and lithium. The grain maps have a slight preference for some orientations. This raises the sample reference speed above the random-orientation value by 0.11\% in aluminum, 0.56\% in iron, and 0.95\% in lithium.

The theory needs the grain correlation $W(r)$, the probability that two points a distance $r$ apart lie in the same grain. We measured it on all 15 maps from $2\times10^6$ random point pairs per map and separation, with directions uniform on the sphere and separations from 0 to $80h$. It falls below $10^{-3}$ beyond about $25h$, and its integral, the correlation length, is $7.39h$. Following \citet{Kube2026energy}, we represent it by a 16-term exponential series $W(r)=\sum_j A_j e^{-r/a_j}$ constrained to $W(0)=1$, the measured initial slope, and the first seven radial moments. Table~\ref{tab:grain-fit} gives the coefficients for the measured slope $hW'(0)=-0.126118$. We used 16 logarithmically spaced lengths from $0.3h$ to $15h$ and resampled the correlation at intervals of $0.1h$ through $60h$ for the fit. The largest absolute error over the measured separations is 0.00123. With 20 or 24 terms instead, the theory curves change by at most 1.5\% in attenuation and 0.03 percentage points in velocity. Frequency and attenuation are scaled by the mean line intercept $a=11.79h$, counted along the grid axes, which is 372.8, 349.7, and 183.2 $\mu$m for aluminum, iron, and lithium. Along a random direction the voxel faces make the initial slope of $W$ steeper, $-1/(7.93h)$; constraining the fit to the axial slope $-1/a$ instead changes the curves by less than 0.1\%. The measured function is far from the exponential of the grain-map generator, $e^{-r/(5.083h)}$. At $10h$ it is 0.300, against 0.140 for the exponential.

\begin{table}[!htbp]
\centering
\caption{Exponential fit to the direction-averaged grain correlation for all three metals. The dimensionless amplitudes $A_j$ and lengths $a_j/h$ use the measured initial slope. The alternating terms nearly cancel at small separations, so we retain extra digits.}
\label{tab:grain-fit}
\small
\begin{tabular}{crr}
\toprule
$j$ & $A_j$ & $a_j/h$ \\
\midrule
$1$ & $-3.4395952566599193$ & $0.3$ \\
$2$ & $29.414512352833096$ & $0.38939101096569795$ \\
$3$ & $-124.45682652990581$ & $0.5054178647362944$ \\
$4$ & $344.99531918181566$ & $0.6560172443659668$ \\
$5$ & $-697.1480629328165$ & $0.8514907266486506$ \\
$6$ & $1080.3524171185222$ & $1.105209449592116$ \\
$7$ & $-1305.4109972133588$ & $1.4345287496850556$ \\
$8$ & $1214.1077225898262$ & $1.8619753336640752$ \\
$9$ & $-833.5669694073773$ & $2.41678819189549$ \\
$10$ & $395.22041369594143$ & $3.13691865777382$ \\
$11$ & $-122.94304217656384$ & $4.071626424892361$ \\
$12$ & $28.068119236489597$ & $5.2848490995449575$ \\
$13$ & $-4.70024466649492$ & $6.859575778909896$ \\
$14$ & $0.5446206923105759$ & $8.903523824485134$ \\
$15$ & $-0.038636769121666546$ & $11.556507143911482$ \\
$16$ & $0.001250084559677028$ & $15.0$ \\
\bottomrule
\end{tabular}
\end{table}

\subsection{Grid, source, and receivers}
\label{sec:grid-source}

This section adds run lengths and speed conventions to Section~5.2 of the main text. The runs end at 10.0 $\mu$s in aluminum and iron and 7.0 $\mu$s in lithium. With time steps of 1.48, 1.42, and 0.684 ns, this takes 6,749, 7,068, and 10,241 steps, and the receiver planes are recorded at every step. The model is linear, so its amplitude only scales the response and does not change attenuation or phase velocity. The larger lithium amplitude keeps the far-receiver signal comparable in magnitude to those in the other metals.

The longitudinal cells per wavelength in Table~3 use $c=V_{0L}$. The shear columns use the random-orientation Voigt shear speed $c=\sqrt{G_{\mathrm V}/\rho}$, with $G_{\mathrm V}=(c_{11}-c_{12}+3c_{44})/5$. The time step uses the largest Christoffel speed $c_{\max}$ over 32,768 directions and is reduced slightly when needed to end the calculation after an integer number of steps. It does not depend on the source frequency.

The paper uses three Courant conventions. $C_{\mathrm{nom}}$ uses the fastest crystal speed $c_{\max}$ and sets the polycrystal time step. $C_{\mathrm{ax}}$ uses the sample reference speed $V_{0L}$ and enters the phase correction, which follows the coherent wave along the receiver direction. In homogeneous isotropic solids the two coincide and are written $C$. The fourth-order values $C_{\mathrm{nom}}^*$ and $C_{\mathrm{ax}}^*$ of Section~\ref{sec:fourth-order} follow the same two conventions.

\subsection{Coherent attenuation and phase velocity}
\label{sec:estimator}

Equations~(24) and (25) of the main text define the attenuation and corrected phase velocity. The time windows start and end where the envelope of the mean trace crosses 1\% of its peak, with half a period of padding at each end. For each metal and frequency, the staggered-grid and finite-element calculations use the same receiver windows, selected from the coherent average of the energy-weighted solver. The transforms use $2^{20}$ points. Values are selected from the zero-padded bins without a further interpolation step. The displayed bins are correlated. The approximate number of independent frequencies per band, estimated from bandwidth times gate duration, ranges from 2.8 to 22.7. Both windowed traces keep the same time origin, and the phase is unwrapped across adjacent bins starting from zero at zero frequency. An error of one period would change the velocity by at least 2\%, far more than the 0.13\% by which neighboring source bands differ.

The phase correction $\epsilon_{\mathrm{FD}}(f)=k_h(f)/k_{0L}(f)-1$, with $k_{0L}=2\pi f/V_{0L}$, is the relative wavenumber error of a homogeneous finite-difference reference.
For the staggered grid we use the axial Courant number of each run. The pure-stress correction uses $C_{\mathrm{ax}}=0.3$. For POGO we use $V_L=V_{\mathrm{raw}}V_{0L}/V_{\mathrm{homo}}$, where $V_{\mathrm{homo}}$ is the measured speed in the homogeneous Voigt reference. At a given frequency the same factor scales the velocity estimate and its confidence interval. For the staggered grid, $\epsilon_{\mathrm{FD}}$ reaches 1.6\% in aluminum, 1.5\% in iron, and 0.6\% in lithium at the highest frequencies. The correction uses $V_{0L}$, while the coherent wave travels at a slightly different speed. Evaluating $S$ with the measured phase velocity instead would change the corrected velocity by at most 0.01\%, in lithium.

At each frequency, $\theta$ denotes the attenuation or phase velocity estimated from all $N=15$ realizations. To obtain $\theta_{(-r)}$, we omit realization $r$, average the remaining traces, apply the fixed receiver windows and repeat the spectral transform and ratio calculation. The mean of these leave-one-out values is $\bar\theta_{(-)}=N^{-1}\sum_{r=1}^{N}\theta_{(-r)}$. The jackknife standard error is
\begin{equation}
\mathrm{SE}_{J}=\left[\frac{N-1}{N}\sum_{r=1}^{N}
(\theta_{(-r)}-\bar\theta_{(-)})^2\right]^{1/2}.
\label{eq:jackknife}
\end{equation}
The plotted 95\% half-width is $t_{0.975,14}\mathrm{SE}_J$, where $t_{0.975,14}$ is the 97.5th percentile of the $t$ distribution with 14 degrees of freedom. The central value uses all 15 maps. For a difference between methods, we omit the same map from both calculations. The resulting intervals describe variation across maps. The choice of window adds uncertainty because its end time determines how much of the later scattered signal enters each receiver spectrum. When amplitude loss between receivers is small, a small change in their spectral ratio can cause a large relative change in attenuation. Removing the half-period padding changed the attenuation by more than its plotted half-width at 21 of 40 frequency bins in aluminum and 17 of 28 in lithium. All 28 changes in iron fell within its half-width. Widening or narrowing the windows by half a period changes attenuation by a median of 0.4--1.0\% in aluminum, 0.1\% in iron, and 2\% in lithium, and by at most 7.4\%. We report this window sensitivity as a separate systematic uncertainty. It is not included in the plotted intervals.

At high attenuation the coherent far-plane signal is small, and leftover incoherent signal could bias the attenuation low. We checked this by splitting the receiver pair. Attenuation from the 30 to 50\% planes and from the 50 to 70\% planes agrees with the 30 to 70\% value within its interval in every case, with no consistent sign. Subtracting the expected incoherent power from the coherent spectra changes the attenuation by at most 0.5\%, in iron at 20 MHz. That case has the weakest far-plane signal, about 3--5 times the scatter of the 15-map mean, where the scatter is the standard deviation across maps divided by $\sqrt{15}$. In lithium at 15 and 20 MHz, where its attenuation curve flattens, the ratio is 12--19.

\subsection{Reference solvers}
\label{sec:reference-solvers}

Section~5.4 of the main text gives the settings of POGO and pure stress. In POGO, each element receives the stiffness expressed in the fixed coordinate axes of its grain. With one element per voxel, POGO has the same number of samples per wavelength as the staggered grid. Reduced integration, which evaluates each element at a single point, needs a small artificial stiffness (hourglass control) and can add a small numerical dissipation. We ran POGO on the homogeneous reference to correct its phase velocity (Section~\ref{sec:estimator}), but did not use that run to correct attenuation. The pure-stress reference, a MATLAB code, uses a collocated second-order finite-difference operator and a two-level stress recurrence \citep{Bahreman2026}. For a homogeneous axial plane wave it has the same dispersion relation as the second-order staggered grid: in homogeneous plane-wave runs, a port of its interior scheme gives pulse speeds that agree with the staggered ones to within 0.001 percentage points, so the same correction applies to it.

Each method uses its own time step for the phase correction and its own receiver spacing, and all use the same procedure to select windows. Where evaluated, the 95\% jackknife half-width of the pure-stress attenuation at band center is 0.6--2.0\%, similar to the staggered-grid results.

\subsection{Energy diagnostics}
\label{sec:energy-diagnostics}
\textit{Energy measure of Fig.~2(a) of the main text.} The unpaired coupling has no guaranteed conserved energy, so we compare both couplings with one measure built from the velocities, the stresses and the grain compliance. Velocity and stress must first refer to the same time. The solver adds half of the stress-induced velocity increment to the preceding half-step velocity,
\begin{equation}
 \bar{\bm v}_h^n=\vvec_h^{n-1/2}
 +\tfrac{\Delta t}{2}\bm M_v^{-1}\bm W_v\widehat{\bm D}_h^0\bm\sigma_h^n
 =\tfrac12(\vvec_h^{n-1/2}+\vvec_h^{n+1/2}).
\label{eq:sync-velocity}
\end{equation}
For a retained sample $(i,\bm x)$, we transfer each Kelvin stress to grid $i$ using the second-order averages of Section~\ref{sec:averages} and apply the compliance of the grain at $\bm x$,
\begin{equation}
 (\bm\varepsilon_{\mathrm{loc}}^n)_i(\bm x)=
 \sum_{j=1}^6(S_K)_{ij}(\bm x)(P_{ij}\sigma_{h,j}^n)(\bm x).
\label{eq:local-strain}
\end{equation}
The curves show $E_{\mathrm{loc}}^n/E_{\mathrm{loc}}^0$, with
\begin{equation}
 E_{\mathrm{loc}}^n=\tfrac12(\bar{\bm v}_h^n)^\trans\bm M_v\bar{\bm v}_h^n
 +\tfrac{h^3}{2}\sum_{i,\bm x}
 \sigma_{h,i}^n(\bm x)(\bm\varepsilon_{\mathrm{loc}}^n)_i(\bm x).
\label{eq:local-energy}
\end{equation}
The velocity mass matrix includes the half volumes at the end faces. The stress sum uses only retained samples. Applying grain compliance after interpolation generally differs from applying $\bm S_h=\bm C_h^{-1}$ in Eq.~(16) of the main text, so this measure is not the exact discrete energy. The dotted curve shows $I_h^n/I_h^0$ from Eq.~(21) of the main text. For this check the triangular solver accumulates strain from zero and evaluates the elastic term as $\tfrac12\|\bm T_h\bm\varepsilon_h^n\|_2^2$.

\textit{Boundary work.} In the physical velocity--stress calculation, let $\bm d^{n+1/2}=\widehat{\bm G}_h\vvec_h^{n+1/2}$. Starting from $U_h^0=0$, the solver accumulates the elastic energy by
\begin{equation}
 U_h^{n+1}-U_h^n=
 \Delta t\,(\bm\sigma_h^n)^\trans\bm W_\sigma\bm d^{n+1/2}
 +\tfrac{\Delta t^2}{2}\|\bm T_h\bm d^{n+1/2}\|_2^2 .
\label{eq:elastic-increment}
\end{equation}
This is the change in the elastic term of Eq.~(16) under the stress update in Eq.~\eqref{eq:physical-step}. It avoids solving for the energy coordinates at every step. We combine $U_h^n$ with the half-step kinetic energy and the cross term of the invariant.

\begin{figure}[!htbp]
\centering
\includegraphics[width=\textwidth]{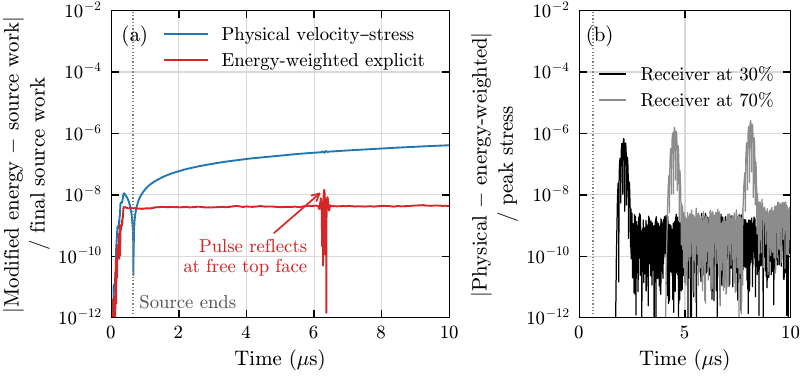}
\caption{Aluminum at 5 MHz on the first map. (a) Rounding error in the energy balance, as a fraction of the final source work. The peak near 6.3~$\mu$s coincides with reflection at the free face. (b) Difference in plane-mean stresses between coordinate systems relative to the trace peak. The dotted line marks the end of loading.}
\label{fig:verification}
\end{figure}

We test the balance on an aluminum polycrystal at 5 MHz. We subtract the accumulated boundary work from the change in modified energy and divide by the final work (Fig.~\ref{fig:verification}). Exact conservation would give zero, so the curves show only the rounding error that remains. The largest absolute residual is $1.45\times10^{-8}$ in energy-weighted variables and $4.13\times10^{-7}$ in physical variables. The energy-weighted residual stays flat after the pulse, apart from a brief spike near 6.3 $\mu$s, when the pulse reflects at the free top face (Fig.~\ref{fig:verification}a). During the reflection the kinetic energy, the elastic energy, and the cross term each change by amounts comparable to the total energy, so their rounding errors no longer cancel. That spike sets the reported maximum. The physical residual grows slowly with time. Rounding errors in the accumulated elastic energy add up from step to step. In homogeneous lithium runs of 30 $\mu$s, both residuals grow with the number of steps but stay below $2\times10^{-5}$ of the source work at or below the stability limit. The energy-weighted residual is largest, $1.1\times10^{-5}$, at the smallest Courant number, after 472,000 steps. The two receiver traces obtained with the different coordinates agree to within $2.7\times10^{-6}$ of the peak stress. Over all metals and source bands, the attenuation of the two forms differs by at most $2\times10^{-7}$ of its value and $V_L/V_{0L}$ by at most $2\times10^{-8}$, less than $0.1\%$ of the 95\% intervals.
\FloatBarrier
\section{Fourth-order check of the phase correction}
\label{sec:fourth-order}

\begin{table}[!htbp]
\caption{Time steps selected to cancel the homogeneous axial phase error at each source frequency. Aluminum and iron share the same $C_{\mathrm{ax}}^*$ and $\Delta t$ to the precision shown. The step counts are relative to the second-order calculation for the same final time.}
\label{tab:fourth-time-steps}
\centering
\small
\begin{tabular}{crrrrrrr}
\toprule
 & \multicolumn{2}{c}{Aluminum and iron} & \multicolumn{2}{c}{Lithium} & \multicolumn{3}{c}{Relative step count} \\
\cmidrule(lr){2-3}\cmidrule(lr){4-5}\cmidrule(lr){6-8}
Frequency (MHz) & $C_{\mathrm{ax}}^*$ & $\Delta t$ (ns) & $C_{\mathrm{ax}}^*$ & $\Delta t$ (ns) & Al & Fe & Li \\
\midrule
5 & 0.053 & 0.26 & 0.026 & 0.066 & 5.6 & 5.4 & 10.4 \\
10 & 0.105 & 0.53 & 0.053 & 0.13 & 2.8 & 2.7 & 5.2 \\
15 & 0.157 & 0.79 & 0.079 & 0.20 & 1.9 & 1.8 & 3.5 \\
20 & 0.208 & 1.04 & 0.105 & 0.26 & 1.4 & 1.4 & 2.6 \\
\bottomrule
\end{tabular}
\end{table}

This section tests the phase correction by nearly removing the need for it. The spatial and temporal phase errors have opposite signs (Eq.~\eqref{eq:phase-error-competing-terms}), so with fourth-order differences one time step cancels them at the source frequency. We select it for each material and source frequency. It is a check, not a production setting, because it needs up to 5.6 times more steps in aluminum and iron and up to 10.4 times in lithium (Table~\ref{tab:fourth-time-steps}), on top of 2.5--7 times the cost per step of the second-order stencil (Section~\ref{sec:kernels-cost}). We still apply the correction for each order before comparing the velocities. A fourth-order run at $C_{\mathrm{nom}}=0.3$ would be cheaper, but its velocity would again depend on a dispersion correction.

At the source center frequency $f=f_0$, $\beta=2\pi f_0 h/V_{0L}$ denotes the phase change over one cell in the homogeneous reference, so that $\pi/S=\beta/2$. Cancellation requires the numerical wavenumber to equal the physical one, $k_h(f_0)h=\beta$. The left side of Eq.~\eqref{eq:fourth-order-dispersion} then becomes $\mathcal D_4(\beta)=\tfrac98\sin(\beta/2)-\tfrac1{24}\sin(3\beta/2)$. We select the smallest positive axial Courant number $C_{\mathrm{ax}}^*$ that satisfies the operator stability condition and
\begin{equation}
\sin\!\left(\frac{C_{\mathrm{ax}}^*\beta}{2}\right)
=C_{\mathrm{ax}}^*\mathcal D_4(\beta),
\qquad C_{\mathrm{ax}}^*>0.
\label{eq:fourth-phase-cancellation}
\end{equation}
The corresponding nominal Courant number is $C_{\mathrm{nom}}^*=(c_{\max}/V_{0L})C_{\mathrm{ax}}^*$.

The cancellation concerns one frequency and direction. It does not remove errors across the pulse bandwidth or those due to grain interfaces, other propagation directions, and boundary closures. We therefore compare the fourth-order calculation at $C_{\mathrm{ax}}^*$ with the second-order production runs on the same 15 grain maps, with the same source, receivers, gates, and estimator.

At each target frequency displayed for both orders, we compare the attenuation ratio and the difference in normalized phase velocity,
\begin{equation}
 \delta_\alpha=100\left(\frac{\alpha_L^{(4)}}{\alpha_L^{(2)}}-1\right),
 \qquad
 \delta_V=100\,\frac{V_L^{(4)}-V_L^{(2)}}{V_{0L}} .
 \label{eq:paired-orders}
\end{equation}
The superscripts denote spatial order. For each of the 15 omissions we remove the same map from both ensembles and form the paired jackknife interval of Section~\ref{sec:estimator}.

Without phase correction, the fourth-order phase velocity differs from its corrected value by at most 0.018\% in all three metals. The uncorrected second-order velocity instead lies 0.05--1.55\% below its corrected value in aluminum, 0.05--1.46\% in iron, and 0.01--0.56\% in lithium. After correction, the largest absolute difference in aluminum is below 0.0093 percentage points. Over the 10--20 MHz bands the largest absolute differences reach 0.18 points in iron and 0.26 points in lithium. These differences include changes in both the spatial stencil and the time step.

\begin{figure}[!htbp]
\centering
\includegraphics[width=\linewidth,height=.67\textheight,keepaspectratio]{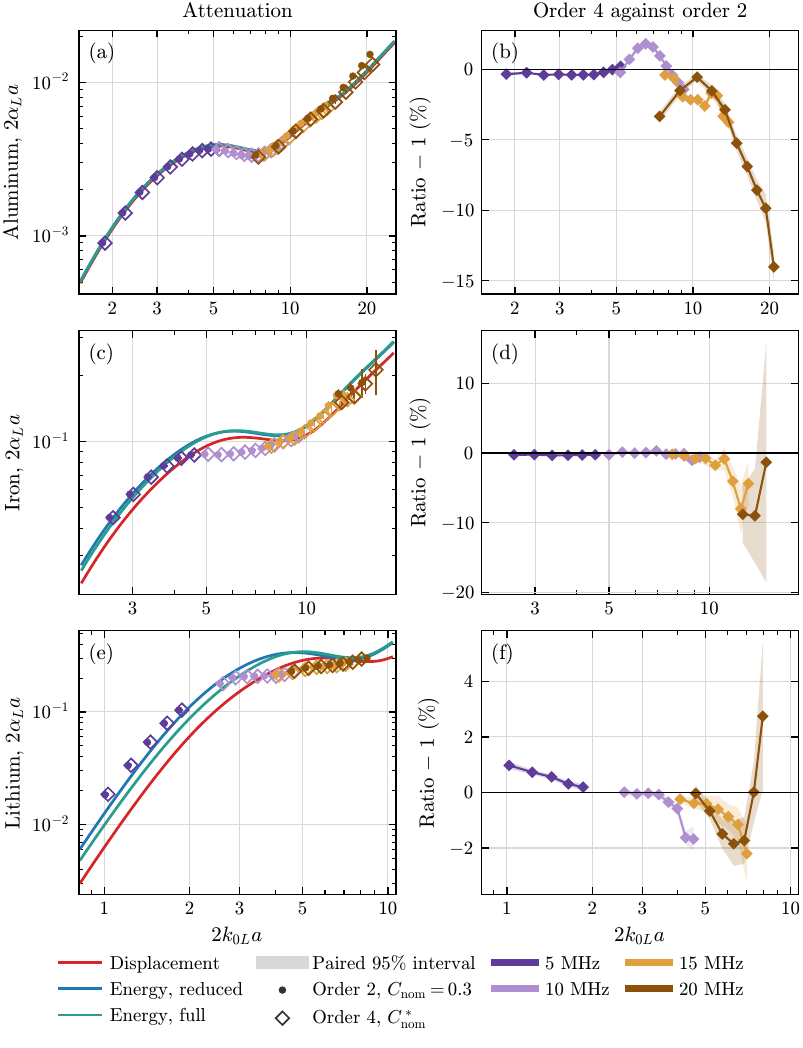}
\caption{Coherent attenuation from the second-order explicit calculation at $C_{\mathrm{nom}}=0.3$ (filled circles) and the fourth-order explicit calculation at the phase-cancellation Courant number $C_{\mathrm{nom}}^*$ (open diamonds) on the same 15 grain maps, for aluminum (a, b), iron (c, d), and lithium (e, f). Colors denote the source frequency. (a, c, e) Normalized attenuation $2\alpha_L a$ with the displacement relation and the reduced and full energy relations of Section~6.1 of the main text. (b, d, f) Fourth-order attenuation divided by second-order attenuation, minus one, at the same frequencies. The shading gives pointwise 95\% paired jackknife intervals for the ratio minus one. The bars in (a, c, e) give the separate 95\% intervals for each order.}
\label{fig:fourth-order-attenuation}
\end{figure}

The attenuations agree to within 2\% at 5 and 10 MHz in all three metals. In lithium, which has half the spacing and therefore 20 cells per longitudinal wavelength at 20 MHz, they agree to within 3\% at every frequency (Fig.~\ref{fig:fourth-order-attenuation}f), consistent with the 3.9\% refinement estimate at that resolution (Section~\ref{sec:refinement}). In aluminum and iron at 15 and 20 MHz the fourth-order attenuation is lower, by up to 4 and 14\% in aluminum and 8 and 9\% in iron, and the difference grows with frequency across the pulse band (Fig.~\ref{fig:fourth-order-attenuation}b, d). The second-order stencil has much the larger spatial error there, so it probably causes most of this difference, although the time step changed as well. This agrees in sign with the lithium refinement in Section~\ref{sec:refinement}, where coarser grids also gave higher attenuation.

\FloatBarrier
\section{Checks on the coherent propagation results}
\label{app:results-checks}
This section collects the checks behind Section~6 of the main text: the theory inputs, controls without grain boundaries, the static limit, the reference solvers and the sources of uncertainty.

\subsection{Theory inputs and receiver windows}
\label{sec:theory-inputs}

The displacement and energy relations use the same density $\rho$ and cubic single-crystal constants $c_{11}$, $c_{12}$, and $c_{44}$ as the simulations and the 16-term fit of Section~\ref{sec:materials}. Their homogeneous reference is the random-orientation Voigt average $V_{0L,\mathrm{random}}$. We used the code of \citet{Kube2026energy}. It follows the root that continues the quasi-static wave in small steps of frequency. With the single exponential $e^{-r/(5.083h)}$, its displacement relation reproduces the unified theory of \citet{Stanke1984} to within 3.2\% in attenuation and 0.03 points in velocity for $2k_{0L}a=1.2$--19.

At the three points in Table~4 of the main text, simulated attenuation is within 2\% of the displacement relation in aluminum and lithium and 11\% above in iron. It is 3, 2 and 26\% below the full energy relation, respectively, in aluminum, iron and lithium. We interpolate the theoretical attenuation in log coordinates at each plotted simulation abscissa. At band centers from 10 to 20 MHz in aluminum and iron, departures range from $-10$ to $+9\%$ for the displacement prediction and from $-15$ to $+3\%$ for the full energy prediction. The estimated 2--4\% resolution error at 10 MHz is indirect, based on the other refinement and order comparisons.

Near $2k_{0L}a=3.7$, the aluminum point is at the center of the 5 MHz band. At this aluminum frequency, widening the receiver windows by half a period at each end lowers $2\alpha_L a$ from 0.0031687 to 0.0031652 (0.11\%). Narrowing them lowers it to 0.0031511 (0.56\%). Applying the same changes to all three metals gives iron-to-aluminum ratios of 24.5--24.7 and lithium-to-aluminum ratios of 66.0--66.1.

\subsection{Homogeneous and single-crystal iron controls}

Two controls without grain boundaries test the bounded setup at 5 MHz in iron. Both use the full $399\times399\times1199$-cell section, the production source and receiver planes, and the receiver windows of the production results.

The first is homogeneous and isotropic, with the Voigt average of the iron constants ($C_{11}=273.6$, $C_{12}=109.6$, and $C_{44}=82.0$ GPa). Staggered time stepping and Chebyshev propagation both give 0.00 Np/m to two decimal places. The raw phase velocity is 5894 m/s, 0.10\% below the exact 5900 m/s, as expected from the grid dispersion at 40 cells per wavelength. The homogeneous POGO runs, in all three metals at all four frequencies, give median attenuations within $\pm0.05$ Np/m. An isotropic solid therefore shows negligible false attenuation.

In the second control, we removed the grain boundaries by giving every cell of one iron map the same crystal orientation. Both time integration methods give an apparent attenuation of 45.9 Np/m. With the grains present, the Chebyshev calculation on the same map gives 110.3 Np/m, close to the 15-map coherent value of about 105 Np/m (median over the plotted bins). The single crystal has no grain boundaries to scatter the wave, so this reduction must come from the loading or from the lateral boundaries.

To separate the two, we repeated the control with fields uniform in $x$ and $y$, which removes the lateral boundaries. The crystal, grid spacing, time step, load, receivers and windows are unchanged. The apparent attenuation then falls below 0.01 Np/m. The normal traction also excites both quasi-shear waves. They carry 4\% of the plane-mean stress but arrive after the windows close, and a load along the quasi-longitudinal polarization gives the same attenuation. The reduction therefore comes from the lateral symmetry planes, which mirror the crystal orientation. For a second crystal orientation the uniform fields again give less than 0.01 Np/m, while sections 100, 200, 300 and 399 cells wide give $-17$, 73, 73 and 45 Np/m. A value that depends on the width in this way, and can be negative, is not a decay rate. It should not be subtracted from the polycrystal result, whose attenuation changes only from 107 to 110 Np/m over the same widths.

The raw phase velocity with symmetry planes is 5700 m/s, 0.35\% below the Christoffel quasi-longitudinal speed along $z$, 5720 m/s. With uniform fields it is 5712 m/s, 0.13\% below, as expected from grid dispersion. The remaining difference comes from the symmetry planes. This control was run for iron at 5 MHz only.

\subsection{Frequency dependence of the attenuation ratios}
The close agreement with squared stiffness contrast near $2k_{0L}a=3.7$ does not hold uniformly across wavelengths. Interpolating each simulated band to common values of $2k_{0L}a$, the iron-to-aluminum ratio stays between 23.6 and 27.6 for $2k_{0L}a=2.8$--11.6, while the displacement relation gives 19.3--29.2 and the reduced and full energy relations 22.4--30.1 and 21.4--30.4. The lithium-to-aluminum ratio is 63--82 for $2k_{0L}a=3.7$--8.1, compared with 67--82 from the displacement relation, 81--94 from the reduced relation, and 84--88 from the full relation, but rises to 90 at $2k_{0L}a=2.8$, where the three relations give 60, 97, and 82. Their wavelength dependence also reflects scattering into longitudinal and shear waves.

\subsection{Static estimates and finite-frequency phase velocity}
The Voigt average assumes that all grains share the same strain, which makes it too stiff. Lithium, with the largest stiffness contrast, falls furthest below it. Near the center of its 5 MHz band, $2k_{0L}a\simeq1.86$ and $V_L/V_{0L}-1\simeq-6.5\%$. Toward the lower-frequency part of that band, for $2k_{0L}a\simeq1.0$--1.35, the energy-weighted velocity levels off near $-7.6\%$. An effective medium, in which the strain may vary between grains, is softer. \citet{Huang2022} found low-frequency velocities close to the self-consistent estimate. For random orientations, the self-consistent speed of lithium is 5767 m/s, which is 6.32\% below $V_{0L,\mathrm{random}}$ and 7.20\% below the sample $V_{0L}$.

The grain maps are weakly textured, so we computed their static effective stiffness with FFT-based homogenization \citep{Lebensohn2001}. The FFT approach and iterative solution are described by \citet{Moulinec1998,Zeman2010}. The results agree with FFTMAD \citep{LucariniSegurado2019} to $10^{-12}$ on small crops and lie between the Voigt and Reuss bounds. Table~\ref{tab:static-velocity} gives the static speeds relative to the sample $V_{0L}$. Measured from their own Voigt speeds, the FFT and random-orientation self-consistent drops in lithium agree to within 0.15 percentage points. Measured from the sample $V_{0L}$, the FFT value lies about one point above the self-consistent value because texture raises the Voigt speed of the maps.

\begin{table}[!htbp]
\centering
\small
\caption{Static quasi-longitudinal speeds along $z$ and their sensitivity to refinement. Speed reductions use the sample $V_{0L}$. All other differences are percentage points. FFT-based calculations use centered periodic crops of $200^3$ cells for aluminum and iron and $256^3$ for lithium. The staggered calculations use $64\times64\times256$-cell columns with the simulation boundary conditions. Each method samples five grain maps per metal. The samples and boundary conditions therefore differ.}
\label{tab:static-velocity}
\begin{tabular}{p{0.53\textwidth}rrr}
\toprule
Quantity & Aluminum & Iron & Lithium \\
\midrule
FFT speed below $V_{0L}$ (\%) & 0.07 & 1.74 & 6.19 \\
Staggered static speed below $V_{0L}$ (\%) & 0.09 & 1.88 & 6.52 \\
\addlinespace
Difference between static estimates & 0.02 & 0.14 & 0.33 \\
Standard error of the column mean & 0.05 & 0.28 & 0.47 \\
Largest change after doubling resolution & 0.001 & 0.009 & 0.03 \\
\bottomrule
\end{tabular}
\end{table}

In lithium, all discretizations level off below the static value (Section~6.3 of the main text), so the simulations have not established agreement with the static limit. To test whether the staggered-grid offset comes from discretization, we also solved the static problem with the production operator. The columns retain the simulation symmetry planes and carry equal uniform tractions on both $z$ faces. We measure strain over the middle half, away from the loaded ends. For a single unrotated crystal the operator returns $C_{33}$ to rounding error.

Doubling the resolution changes the static speeds very little. Tripling it in three lithium columns changes the speed by at most 0.02 percentage points. These changes are too small to explain the lithium propagation offset. The static estimates also agree within the sampling uncertainty, although this comparison is weaker because the columns are narrower than the FFT crops and the production section. For lithium, the standard deviation across the larger FFT crops is 0.09 points. FFT crops as narrow as the columns vary much more, with a standard deviation of 1.07 points. We did not compute the static limits of the POGO and pure-stress discretizations.

The full energy prediction approaches the static value nonmonotonically. In lithium it passes through a minimum of $-7.41\%$ at $2k_{0L}a\simeq1.5$, 1.3 points below its own low-frequency value, before rising (Fig.~5(f) of the main text). The displacement relation has a shallower minimum, $-5.71\%$, and lies 0.9--2.2 points above the staggered-grid velocities in the 5 MHz band. The full relation lies within 0.8 points of them, and within 1.1 points of POGO. The reduced relation dips further, to $-8.21\%$ at $2k_{0L}a\simeq1.45$, and lies 0.3--1.4 points below the staggered-grid velocities. The level part of the curve near $-7.6\%$ is consistent with this dispersive minimum rather than a static limit. \citet{Kube2026energy} found the same minimum in the finite-element results of \citet{Huang2022} and in independent simulations of lithium. At the five plotted frequencies in the lithium 5 MHz band, define the logarithmic discrepancy for each relation as $L=\ln(\alpha_L^{\rm sim}/\alpha_L^{\rm theory})$. Interpolating each prediction at the same normalized wavenumber as the simulation, as in Section~\ref{sec:theory-inputs}, gives $100(1-L_{\rm full}/L_{\rm disp})=45$--$51\%$ and $100(1-L_{\rm reduced}/L_{\rm disp})=68$--$83\%$ (Section~6.2 of the main text).

The comparison between spatial orders checks that these trends are physical rather than numerical, because the fourth-order results need little phase correction. In aluminum they agree with the corrected second-order results to 0.01 points, which supports interpreting their shared velocity trend as a material response over the tested range. In iron and lithium the differences are small at 5 MHz, although pairing can resolve them. At 10--20 MHz the fourth-order velocities exceed the corrected second-order results by up to 0.18 and 0.26 points, respectively (Section~\ref{sec:fourth-order}), so the corrected second-order velocities of Fig.~5 of the main text are slightly low there.

\subsection{Comparisons of the reference discretizations}
At the frequencies plotted in Fig.~5 of the main text, the corrected POGO phase velocity exceeds the staggered-grid value by 0.006--0.018\% in aluminum, 0.10--0.35\% in iron, and 0.26--0.67\% in lithium. The finite elements represent each voxel with a single grain stiffness. The staggered grid also transfers strain components between neighboring locations. As the stiffness contrast increases, a given difference in the strain near an interface can produce a larger difference in stress. This offers one possible explanation for the material trend. Under refinement of one iron map at 5 MHz, the same-grid velocity difference between POGO and the staggered grid falls from 0.67\% at 10 cells per wavelength to 0.02\% at 80 (Fig.~\ref{fig:scaling}a), so these offsets are at least partly discretization error. The fourth-order runs point the same way: in iron and lithium at 10--20 MHz they raise the corrected staggered velocity by up to 0.18 and 0.26 points, toward POGO (Section~\ref{sec:fourth-order}). Replacing the triangular by the octant coupling removes most of the offset, but on refined maps the triangular velocity is the closer of the two to their common limit (Section~\ref{sec:couplings}).

The pure-stress phase velocity remains close to the other estimates, but its attenuation is higher than the staggered-grid value (Section~6.4 of the main text). The 5 MHz lithium difference, 25--106\%, is less reliable because its usable band is narrow: only about half of the 200 frequency bins pass the amplitude threshold. We repeated the comparison on one realization per metal at 5 and 20 MHz using the same time-step rule for both methods. This check used shorter receiver windows than the production results, the same for both methods, and in iron at both frequencies and in lithium at 5 MHz they cut part of the pulse. In the other three cases, aluminum at 5 and 20 MHz and lithium at 20 MHz, pure stress still predicted 9--21\% higher attenuation than the staggered grid.

\subsection{Uncertainty summary}
Table~\ref{tab:uncertainty} separates sampling uncertainty from sensitivity to numerical choices. The entries are neither independent nor bounds to be added in quadrature.
\begin{table}[!htbp]
\caption{Uncertainties of the staggered-grid attenuation, relative to the measured value. Only the map-to-map intervals are shown as bars in Fig.~5 of the main text. A dash means not measured.}
\label{tab:uncertainty}
\centering
\small
\begin{tabular}{>{\raggedright\arraybackslash}p{0.36\textwidth}cccc}
\toprule
Source & Aluminum & Iron & Lithium & Section \\
\midrule
Map-to-map, 95\% interval at band center, 5 / 20 MHz & 0.7 / 2.4\% & 1.1 / 7.4\% & 1.6 / 2.0\% & \ref{sec:estimator} \\
Map-to-map, 95\% interval at band center, 10 MHz & 0.8\% & 1.3\% & 1.2\% & \ref{sec:estimator} \\
Receiver window, $\pm$ half a period (median) & 0.4--1.0\% & 0.1\% & 2\% & \ref{sec:estimator} \\
Lateral width, 300 to 399 cells, 5 MHz (last step) & $+1.5$\% & $+1.4$\% & $+5.0$\% & \ref{sec:refinement} \\
Resolution, 5 MHz (coarsened geometry) & -- & about 1\% & -- & \ref{sec:refinement} \\
Resolution, 20 MHz (Al, Fe estimated) & 10--20\% & 10--20\% & about 4\% & \ref{sec:refinement} \\
Order 4 against order 2, largest, 15 / 20 MHz & 4 / 14\% & 8 / 9\% & 2 / 3\% & \ref{sec:fourth-order} \\
Octant against triangular coupling, all bands, mean / largest & 3.2 / 6.8\% & 4.3 / 9.0\% & 4.0 / 7.4\% & \ref{sec:couplings} \\
Isotropic control, 5 MHz & -- & 0.0\% & -- & \ref{app:results-checks} \\
\bottomrule
\end{tabular}
\end{table}

\FloatBarrier
\section{Benchmark scope and implementation}
\label{sec:cost}

The production grid holds approximately 1.72 billion velocity and stress values on 190,881,999 cells. The fixed-grid comparison uses single precision on one workstation with two 48 GiB RTX A6000 GPUs.

\begin{figure}[!htbp]
\centering
\includegraphics[width=\textwidth]{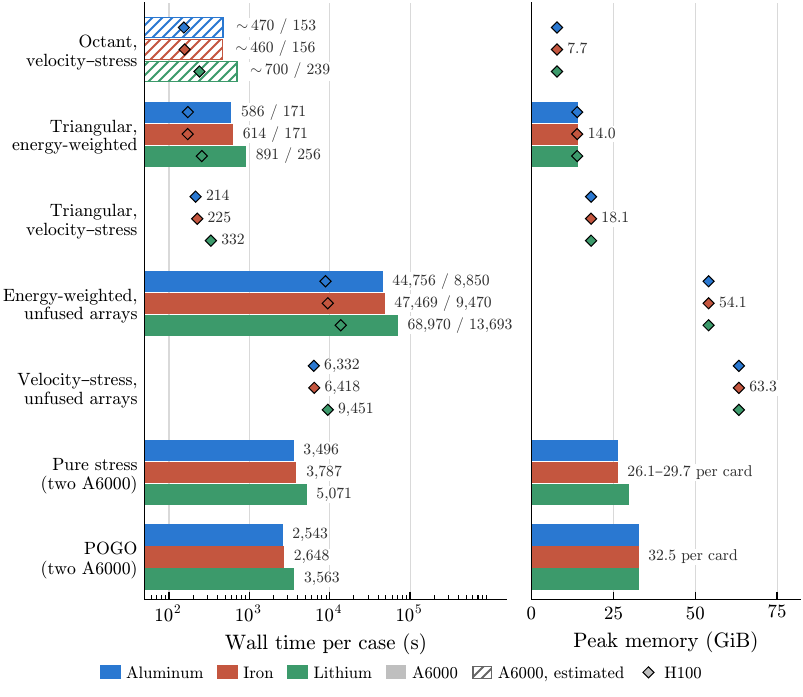}
\caption{Wall time per case and peak memory per card for second-order solvers and POGO. Bars are measured on the RTX A6000 workstation, hatched bars are estimated for the same card, and diamonds are measured on one H100. Where two times are given, the first is for the A6000. The unfused velocity--stress version did not fit on one A6000, and the A6000 memory of the unfused energy-weighted version was not recorded.}
\label{fig:benchmark}
\end{figure}

Table~5 of the main text gives the times and memory. The timing scopes and memory accounting differ across implementations (Table~\ref{tab:timing-scope}). Figure~\ref{fig:benchmark} collects all solvers, including the unfused versions, which apply each operation as a separate array step.

\begin{table}[!htbp]
\caption{Work included in the reported timings. Hardware allocations and numerical results are given in Table~5 of the main text.}
\label{tab:timing-scope}
\centering
\small
\begin{tabular}{p{0.19\textwidth}p{0.71\textwidth}}
\toprule
Method & Timing scope \\
\midrule
Staggered grid & Startup, material loading, operator construction, kernel compilation, propagation, energy and boundary-work measurements, and output. \\
\addlinespace
Pure stress & Time stepping, parallel-worker startup, transfer of recorded stress signals, and output. Material preprocessing is excluded. \\
\addlinespace
POGO & Simulation with model construction and GPU partitioning. Shared setup is divided among four frequency solves. Subsequent output conversion is excluded. \\
\bottomrule
\end{tabular}
\end{table}

Setup time and the cost per unit of simulated time are separated by two shorter runs, usually 0.5 and 1 $\mu$s, and the full duration follows by extrapolation. Repeated H100 estimates differ by up to 7\%. The octant runs omit the plane images that the other staggered runs store every ten steps, which changed the energy-weighted times by at most 4\%.

The octant solver was not run on the A6000. Its times there are estimated as the H100 octant time multiplied by 2.9--3.0, the ratio of the two cards for the energy-weighted solver with identical kernels. For another fused solver in the same code the ratio was 2.1--2.6, so the estimates may be too high by up to about a third. The measured A6000 times of the triangular solver precede the kernel change described under \emph{Triangular structure} below, which shortened the H100 runs by 11--18\%.

\subsection{GPU implementation}
\label{sec:kernels}
Four choices account for the speed and memory of the staggered solvers.

\textit{Material storage.} Each cell stores the index of its grain, and the stiffness or factor matrices are stored once per grain. For 46,901 grains the table takes 6.4 MiB in single precision. Storing 21 constants per cell would take 14.9 GiB, more than the whole second-order energy-weighted solver.

\textit{Fused passes.} One time step of the triangular coupling is four passes over the grid: the velocity differences, the transfer $\bm T_h$, its return $\bm T_h^*$ and the stress divergence. Each pass reads its neighbors, applies the grain coefficients and writes its result in one kernel, without storing intermediate averages. The octant coupling needs two passes, because the velocity differences, the octant average and the stress update fit in one kernel. A version that applies every difference and transfer as a separate array operation gives the same results and is kept for verification. It is about 30--80 times slower on the same hardware because of its many kernel launches and temporary arrays.

\textit{Triangular structure.} The factor $\bm R_K$ has no entries above the diagonal, so the kernels omit those reads. This removes 24 of the 78 strain reads in the forward transfer and 51 of the 108 reads in the return. It shortened a lithium run by 16\% and left the single-precision results unchanged bit for bit.

\textit{Fields.} The energy-weighted solver stores 18 single-precision fields: the nine components of the state, three velocity increments and six stresses. The physical triangular form needs about six more, and took 18.1 GiB against 13.9 GiB. The octant solver stores only its nine fields and the grain index and took 7.7 GiB.

\subsection{Measured cost per step}
\label{sec:kernels-cost}
On one H100, a second-order step takes 23--25 ms with the energy-weighted triangular solver, 31--32 ms with the triangular solver in physical variables and 22--23 ms with the octant solver, all with energy records. The energy-weighted solver therefore updates about 8 billion cells per second. Without energy records an octant step takes 18--19 ms. The cost per step is nearly the same in the three metals, and lithium takes 1.52 times as many steps as aluminum.

Fourth-order runs read four times as many points in each two-axis transfer. Over repeated runs a full case takes 618--645 s in aluminum, 649--657 s in iron and 1657--1703 s in lithium with the energy-weighted solver, and 536--558, 567--573 and 1327--1344 s in physical variables. The fourth-order kernels do not use the triangular structure. A step costs 2.5--4 times as much as at second order in aluminum and iron and 4--7 times as much in lithium. The extra cost in lithium was the same in every repetition, although iron and lithium use the same kernels and grain map. We have not identified its cause.
\FloatBarrier
\section{Comparison of the triangular and octant couplings}
\label{sec:couplings}
This section gives the tests behind Section~4.3 of the main text. They change only the material coupling $\bm C_h$. The fields, differences, boundary conditions and time integration are those of the second-order scheme. The sparse operators used in the small tests reproduce the production strain, divergence and triangular coupling to $10^{-15}$. The octant operator agrees with the \texttt{half\_staggered} mode of the homogenization code of \citet{Ospald2019} to $4\times10^{-16}$.

\subsection{Polycrystal with 21 independent constants and stability}
The 21-constant material uses the 21 elastic constants and the density, 2623 kg m$^{-3}$, measured by \citet{Brown2016} for their composition An$_0$. In GPa,
\begin{equation}
\bm C=
\begin{bmatrix}
68.3&32.2&30.4&4.9&-2.3&-0.9\\
&184.3&5.0&-4.4&-7.8&-6.4\\
&&180.0&-9.2&7.5&-9.4\\
&&&25.0&-2.4&-7.2\\
&\text{sym.}&&&26.9&0.6\\
&&&&&33.6
\end{bmatrix}
\end{equation}
in engineering Voigt order $xx,yy,zz,yz,xz,xy$. The grain geometry comes from the first map and every grain has a uniformly random orientation. The random-orientation Voigt speed is 6717 m/s and the fastest crystal speed is 8406 m/s.

On $8^3$ and $10^3$ crops with 11 and 13 grains, the unpaired operator has growth rates of $1.5\times10^{-3}$ and $1.6\times10^{-3}$ relative to its largest angular frequency. The triangular and octant operators have none. The critical Courant numbers in the $c_{\max}$ convention are 0.716 and 0.720 for the triangular coupling and 0.696 and 0.689 for the octant coupling. On the crops of the three metals they differ by less than 1\%.

The free evolution in Fig.~2(b) of the main text uses a $32^3$ crop with 33 grains, a smooth initial velocity pulse, $c_{\max}\Delta t/h=0.3$ and double precision. The plotted energy is the kinetic energy at the mean of adjacent half-step velocities plus the octant elastic energy of the accumulated strain. This measure is the same for all three schemes and is positive for any strain. It differs from the diagnostic of Section~\ref{sec:energy-diagnostics}, which applies the grain compliance to interpolated stresses. After 20,000 steps it has grown by a factor of $1.2\times10^{10}$ with the unpaired coupling. With the triangular coupling it stays between 1.00 and 1.03 times its initial value. The modified energies $I_h^n$ of the triangular and octant couplings vary by $2.2\times10^{-16}$ and $4.4\times10^{-16}$.

\subsection{Single crystals and bicrystals}
We compare plane-wave phase velocities with the Christoffel solutions at 10 cells per wavelength for 500 random orientations and 200 directions. Table~1 of the main text lists, for the least accurate of the three modes, the median over orientations of the largest error over directions. In one crystal the octant and unpaired operators coincide. In aluminum both couplings give 1.6\%. In lithium the octant error is largest for the slow shear mode, whereas for the longitudinal mode it is smaller than the triangular error (1.9 versus 2.7\%).

For the bicrystals, a quasi-longitudinal plane wave meets a flat boundary between two randomly rotated grains. With the tangential wavenumber fixed, the semidiscrete problem reduces to one dimension and is solved without time stepping or artificial boundaries. The six complex coefficients are normalized by power flux and compared with the exact solution. Power is conserved to $4\times10^{-13}$. Table~\ref{tab:oblique} gives the median over grain pairs of the largest of the six errors. The two couplings have similar amplitude errors at normal incidence, so the difference there lies mainly in phase. The amplitude errors converge at second order for both couplings. The complex errors converge at about first order, except for the octant coupling in iron at normal incidence, where the order is higher.
\begin{table}[!htbp]
\centering
\small
\caption{Median error of the power-normalized scattering coefficients of a random bicrystal (\%), 101 pairs in lithium and 100 in iron. Resolution refers to the shortest shear wavelength of the two grains in the incident direction.}
\label{tab:oblique}
\begin{tabular}{llrrrrrr}
\toprule
& & \multicolumn{3}{c}{Triangular} & \multicolumn{3}{c}{Octant} \\
\cmidrule(lr){3-5}\cmidrule(lr){6-8}
Metal & Incidence & 8 cells & 16 & 32 & 8 cells & 16 & 32 \\
\midrule
Iron & $0^\circ$ & 2.74 & 1.37 & 0.68 & 0.94 & 0.30 & 0.13 \\
 & $20^\circ$ & 3.31 & 1.62 & 0.81 & 0.87 & 0.34 & 0.16 \\
 & $40^\circ$ & 3.80 & 1.91 & 0.95 & 0.88 & 0.39 & 0.19 \\
\addlinespace
Lithium & $0^\circ$ & 4.35 & 2.14 & 1.03 & 1.69 & 0.72 & 0.36 \\
 & $20^\circ$ & 4.76 & 2.33 & 1.16 & 1.79 & 0.80 & 0.40 \\
 & $40^\circ$ & 6.03 & 3.01 & 1.50 & 1.86 & 0.94 & 0.47 \\
\bottomrule
\end{tabular}
\end{table}

\subsection{Static polycrystal stiffness}
The effective stiffness of two periodic $8^3$-voxel lithium polycrystals with 12 Voronoi grains was computed with each voxel divided into up to $10^3$ cells. The reference is the mean of extrapolations from 6, 8 and 10 cells per voxel edge, which agree between couplings within 0.2\%. At four cells per voxel edge the error of the $6\times6$ stiffness in the Frobenius norm is 0.79 and 0.76\% for the triangular coupling and 2.2 and 2.0\% for the octant coupling. At ten it is 0.33 and 0.31\% against 1.1 and 1.0\%. The mean axial modulus at four cells is within 0.02\% for the triangular coupling and 1.3\% too high for the octant coupling.

\subsection{Attenuation and phase velocity}
The pulse calculations use $40\times40\times120$ base maps, one for iron at 5 MHz, three for lithium at 10 MHz and three for the 21-constant material at 5 MHz, with the source, boundaries and estimator of the main text. Repeating voxels refines every map from 10 to 100 cells per longitudinal wavelength, which gives up to 192 million cells. The runs use single precision on one H100. The same kernels on a laptop GPU, run up to 60 cells per wavelength, agree to within $3.3\times10^{-6}$ in attenuation and $2.3\times10^{-7}$ in velocity on the first map of each material. Those triangular runs in iron reproduce the refinement spectra of Section~\ref{sec:refinement} to within $1.1\times10^{-6}$ in attenuation at 10 and 20 cells per wavelength and to within $6\times10^{-4}$ at 30.

At 100 cells the couplings still differ in attenuation by 0.35\% in iron, 0.41--1.1\% in lithium and at most 0.25\% in the 21-constant material, and in velocity by 0.07, 0.33 and 0.18--0.20\%. The velocity difference decreases at an observed order of 0.8--1.0 between 20 and 100 cells in every material, and the attenuation difference at 1.1--2.1. An $h^2$ extrapolation is therefore not justified for the corrected velocity.

We use the common limit of the two couplings as the reference. For each map and frequency, a least-squares fit
\begin{equation}
 y_k(h)=y_0+a_kh+b_kh^2,\qquad k=\text{triangular, octant},
\label{eq:joint-limit}
\end{equation}
shares one limit $y_0$ between both couplings and uses the results at 40--100 cells. The fit residuals are at most 0.001\% in velocity and 0.013\% in attenuation, so the data are consistent with a common limit. Fitting 30--100 or 60--100 cells instead moves $y_0$ by a median of at most 0.012\% in velocity and by at most 0.10\% in attenuation in iron and lithium and 0.35\% in the 21-constant material. These values are the gray bands in Fig.~3 of the main text. In iron and lithium the limiting velocity lies between the two results at 100 cells, close to the triangular one. In the 21-constant material the triangular velocity at 40--100 cells agrees with the limit to within its uncertainty. At 10--30 cells the velocity approaches the limit from below with the triangular coupling and from above with the octant coupling. On the coarsest grid, the triangular coupling overestimates attenuation in every material. The octant coupling underestimates it in iron and lithium and overestimates it in the 21-constant material.

Because this reference uses both couplings, we also fitted each coupling alone with the same two terms. Table~\ref{tab:separate-limits} compares the two separate limits and repeats the ranking with eight references: common fits from 30, 40 and 60 cells, separate fits of each coupling from 30 and 40 cells, and the mean of the separate limits from 40 cells. The triangular velocity error is smaller for every reference at every resolution on every map. The attenuation ranking is also the same for every reference, except in the 21-constant material above 40 cells, where the errors are comparable to the uncertainty of the limit.
\begin{table}[!htbp]
\centering
\small
\caption{Separate limits of the two couplings and range of the error ratios over eight references. The gap is the median difference between the separate limits from 40--100 cells. Ratios are octant error over triangular error at 10 and 20 cells per longitudinal wavelength, so a value above one favors the triangular coupling.}
\label{tab:separate-limits}
\setlength{\tabcolsep}{3.5pt}
\begin{tabular}{lcccccc}
\toprule
& \multicolumn{3}{c}{Velocity} & \multicolumn{3}{c}{Attenuation} \\
\cmidrule(lr){2-4}\cmidrule(lr){5-7}
Map & Gap (\%) & 10 cells & 20 cells & Gap (\%) & 10 cells & 20 cells \\
\midrule
Iron & 0.004 & 2.05--2.15 & 2.61--2.89 & 0.032 & 0.08--0.10 & 0.30--0.32 \\
Lithium, 1 & 0.021 & 1.40--1.49 & 1.90--2.11 & 0.092 & 0.51--0.52 & 1.09--1.19 \\
Lithium, 2 & 0.021 & 1.47--1.57 & 1.91--2.13 & 0.146 & 0.35--0.36 & 1.04--1.12 \\
Lithium, 3 & 0.023 & 1.35--1.44 & 2.29--2.61 & 0.071 & 0.59--0.60 & 2.48--2.69 \\
21-constant, 1 & 0.014 & 2.09--2.20 & 5.61--7.21 & 0.013 & 0.31--0.31 & 0.32--0.33 \\
21-constant, 2 & 0.015 & 2.11--2.28 & 6.57--8.67 & 0.023 & 0.37--0.38 & 0.37--0.38 \\
21-constant, 3 & 0.013 & 2.93--3.14 & 10.51--16.12 & 0.009 & 0.20--0.22 & 0.18--0.23 \\
\bottomrule
\end{tabular}
\end{table}

The unpaired coupling stayed bounded during a short pulse on the one map of the 21-constant material tested. Its attenuation was still 1.8\% low at 40 cells, so a run without visible growth is not necessarily accurate.

\subsection{Production runs with both couplings}
\begin{figure}[!htbp]
\centering
\includegraphics[width=\textwidth]{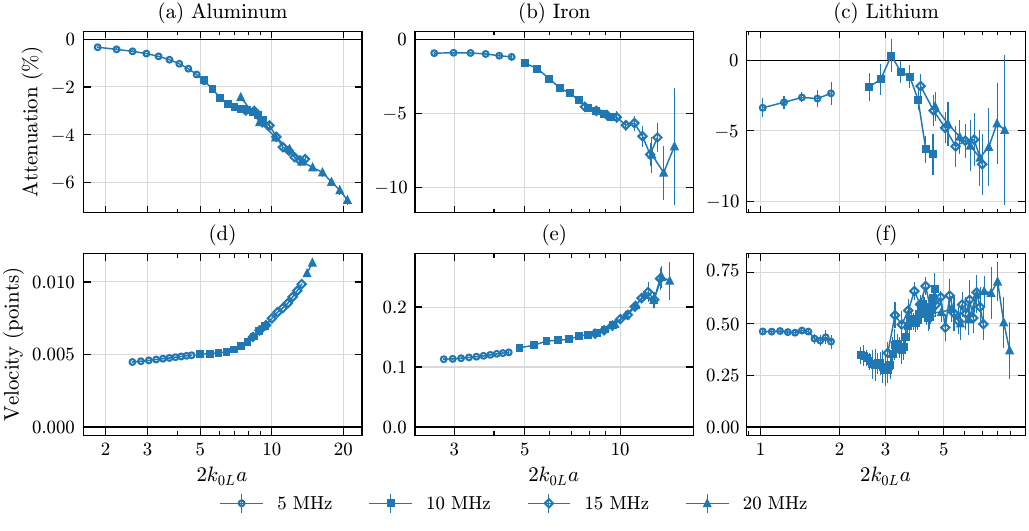}
\caption{Octant minus triangular coupling on the 180 production cases: attenuation relative to the triangular value (a--c) and corrected phase velocity in percentage points of $V_{0L}$ (d--f). Bars are 95\% jackknife intervals that omit the same map from both couplings.}
\label{fig:coupling-difference}
\end{figure}

Figure~\ref{fig:coupling-difference} shows the difference between the couplings on the 180 production cases. The octant runs use the grids, time steps, source and receivers of the triangular runs. Because the scheme is linear, one run per map and metal with a unit traction in the first step gives the response to all four sources by convolution. Direct runs of the first map at every metal and frequency agree with the convolved traces to within $3\times10^{-7}$ of the peak, and in these runs the energy and the source work differ by at most $2\times10^{-8}$ of the final work. The same driver with the triangular coupling reproduces the iron traces of the main solver to within $4.3\times10^{-6}$. In a homogeneous isotropic solid the two couplings coincide, so the same phase correction applies to both. The paired jackknife intervals exclude zero at all but two of the plotted points, both in lithium attenuation.

\clearpage
\phantomsection
\addcontentsline{toc}{section}{References}
\renewcommand{\bibfont}{\small}
\setlength{\bibsep}{1pt}
\bibliographystyle{elsarticle-harv}
\bibliography{references}